\documentclass[preprint,12pt]{elsarticle}

\usepackage{graphics}
\usepackage{graphicx}
\usepackage{float}
\usepackage{epsfig}
\usepackage[footnotesize]{caption}
\usepackage{amssymb}
\usepackage{amsmath}
\usepackage{amsthm}
\usepackage{bm}
\usepackage{booktabs}
\usepackage{multirow}
\usepackage{array}
\usepackage{url}
\usepackage[utf8]{inputenc}
\usepackage[T1]{fontenc}
\biboptions{numbers,sort&compress}
\usepackage{makecell} 

\usepackage{hyperref}
\hypersetup{colorlinks=true,
	linkcolor=blue,
	anchorcolor=blue,
	citecolor=blue}
\usepackage[ruled,linesnumbered]{algorithm2e}

\usepackage{geometry}
\journal{Applied Soft Computing}

\begin{document}

	
	\begin{frontmatter}
		
		
		
		\title{SFRUNet: Stream Function Reconstruction U-Net for Efficient Tool Path Planning on B-spline Surfaces}	
				\author[mainaddress1]{Ying-Shi Li} 
				\author[mainaddress1]{Jiao Huang}
				\author[mainaddress1]{Chong-Jun Li\corref{correspondingauthor}}
				\cortext[correspondingauthor]{Corresponding author}
				\ead{chongjun@dlut.edu.cn}
				\address[mainaddress1]{School of Mathematics Science, Dalian University of Technology, Dalian, 116024, China}
		
		\begin{abstract}
			
			In computer numerical control (CNC) machining, the method of vector field-based stream function reconstruction is particularly effective for generating streamlined tool paths with high machining efficiency. The core mathematical challenge involves constructing an optimal stream function based on a proper vector field. Then, the tool paths with good machining performance can be obtained by extracting streamlines derived from the iso-level curves of the stream function. Conventional methods typically formulate the problem as a functional energy minimization model solved by different numerical algorithms. These approaches are usually time-consuming, thus reducing the computational efficiency. To overcome this limitation, this paper proposes a novel global tool path planning method driven by a soft computing approach. Specifically, an end-to-end Stream Function Reconstruction U-Net (SFRUNet) is developed as an intelligent surrogate model to generate global boundary-conformal tool paths. Based on the method of tool path generation by corresponding stream functions and the representation of the design surfaces and stream functions by tensor product B-spline functions, the core task is to find a good mapping between the control mesh tensors of the surfaces and the control coefficient matrices of the stream functions by the U-Net. A comprehensive B-spline surface dataset containing various types of B-spline surfaces with their corresponding stream functions is constructed to facilitate the training and validation of the SFRUNet. As a result, the proposed SFRUNet can reconstruct the stream function in milliseconds while preserving the precision of the tool paths and the machining efficiency. Experimental results verify the effectiveness of the proposed method.
		\end{abstract}	
		
		
	\end{frontmatter}

	\section{Introduction}
	\label{sec1}
	
	In computer-aided design (CAD)/computer-aided manufacturing (CAM) systems, B-spline surfaces have been one of the industrial standards for complex shape representation for several years \cite{Fundamentals_1993,NURBS_1995}. These surfaces were typically machined on computer numerical control (CNC) machines using some traditional tool path planning methods, including the iso-parametric \cite{ISOP}, the iso-planar \cite{ISOPLANAR}, and the iso-scallop height methods \cite{ISOSH,ISOSH1996}. The main strategy of these methods is offsetting an initial tool path to generate all paths by considering local geometric properties of the surfaces, while ignoring the physical constraints of machine capabilities \cite{Lasemi2010}. Recently, vector field-based methods \cite{Review2022} have gained significant attention, as they can effectively reflect the machining intents of designers in tool path planning. These methods usually start by constructing a vector field on the design surface via different criteria, such as maximum machining strip width \cite{Chiou2002}, maximum feedrate \cite{Feedrate_2014}, minimum cutting force \cite{Cutting_force_2005}, or other specific design intentions. Subsequently, several strategies, including primary path selection and offsetting \cite{Chiou2002,Giri2005,Li2011,Su2020} and surface subdivision \cite{Kumazawa2015,LiuXu2015,XuKe2019,Ma2020} have been applied to generate tool paths guided by the vector field to meet specified machining requirements. 
	
	Generally, the vector field of maximum machining strip width is preferred for generating paths, as it indicates the shortest total length if there is no overlapping between adjacent strips. Based on this type of vector field, an offsetting-based method has been proposed by Chiou and Lee \cite{Chiou2002}. A primary path was selected and then propagated to generate the other paths in a predefined direction through offsetting until the whole surface was covered. Following this idea, some improved offset search strategies \cite{Giri2005,Li2011,Su2020} were developed, aiming to find an optimal initial path for the offsetting process. These methods are still within the scope of the traditional tool path planning methods. Consequently, the generated paths gradually deviate from the preferred directions as offsetting continues \cite{SunShuoxue2017}. To mitigate these problems, Kumazawa et al. \cite{Kumazawa2015} and Liu et al. \cite{LiuXu2015} subdivided the surface into subregions by considering the distributions of directions in different regions. Then, the iso-scallop tool paths were generated within each subregion. Several improvements on this work were also developed \cite{XuKe2019,Ma2020}. Nevertheless, these methods can not effectively handle the transitions of tool paths near the boundary of the adjacent regions, thus decreasing their real machining efficiency \cite{SunShuoxue2017,ZCQ2024}. 
	
	\begin{figure}[H]
		\centering
		\includegraphics[width=0.9\linewidth]{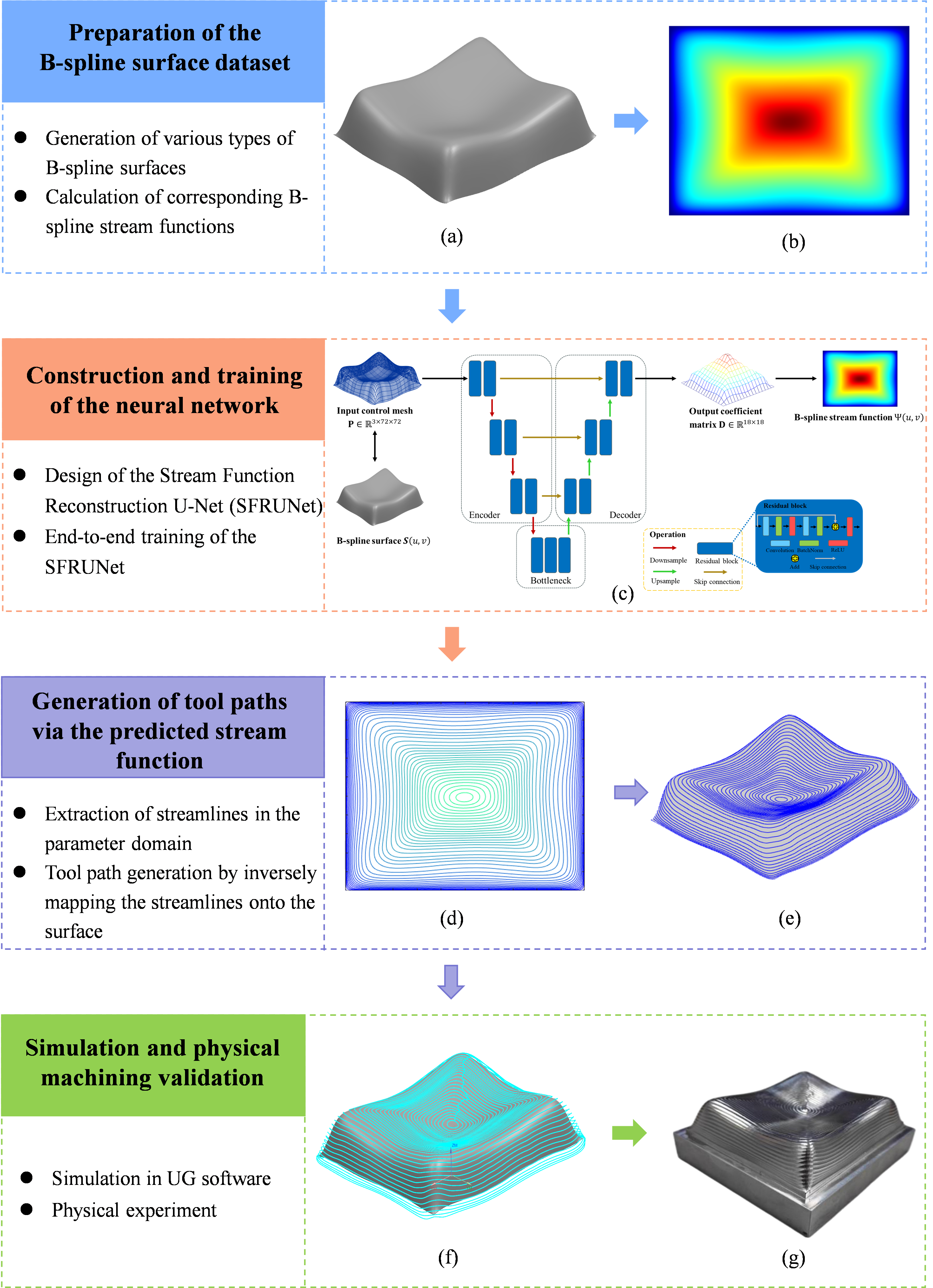}
		\caption{Flowchart of the proposed method. {(a) A B-spline surface representation of a tooth model, (b) The B-spline stream function corresponding to the B-spline surface, (c) The Stream Function Reconstruction U-Net (SFRUNet) developed to learn the mapping relationship between the B-spline surface and the stream function by end-to-end training, (d) Streamlines extracted in the parameter domain via iso-level curves of the predicted stream function, (e) Tool paths generated by inversely mapping the streamlines onto the surface, (f) Simulation results of the tool paths in UG software, (g) Physical machining result.}}
		\label{fig:flowchart}
	\end{figure}
	
	To address the aforementioned problems, a scalar field-based method, referred to as the stream function reconstruction algorithm, has been presented. This method seeks to define a scalar function on the surface and generate global paths based on the iso-level curves of the function \cite{Huo2019,Zou2021P}. Sun et al. \cite{SunShuoxue2017,Sun2018Iso} represented the stream function using B-spline expressions and generate tool paths for non-uniform rational B-spline (NURBS) surfaces. To enhance computational efficiency, Li et al. \cite{Li_2025} presented a piecewise Coons stream function reconstruction method on adaptively hierarchical T-meshes. Huang et al. \cite{Huang_2025} further enhanced this approach by using cubic spline interpolation basis functions defined on hierarchical quadrilateral meshes to represent the stream function. 
	
	Additionally, other developed scalar field-based methods, including the geodesic distance field-based method, have also appeared. Liang et al. \cite{Liang2020,Liang2022} proposed a boundary-based tool path generation method based on the shortest boundary path graph. This method utilizes the Dijkstra algorithm to calculate the geodesic distance field with high computational complexity. To simplify the geodesic distance field computation process, Crane et al. \cite{Crane_2017} have previously proposed a heat method that reformulated the problem to solve sparse linear systems. Based on this framework, heat theory-based methods \cite{Zou2021} have attracted attention for creating smooth, boundary-conformal tool paths. 
	
	Among the above methods, stream function reconstruction is preferred for creating smooth tool paths that enhance machining efficiency, where the stream function can be seen as a bridge between the input surface and the output streamlined tool paths. Consequently, the core mathematical problem in this approach is constructing an optimal stream function based on a proper vector field. Previous studies usually transform the problem into a functional energy minimization model and use different numerical approaches to solve it. {Recent advances have further incorporated multi-axis trajectory and orientation control \cite{Farouki2014,Bizzarri2023}, as well as various adaptive strategies \cite{motion1,motion2, motion3} to refine tool motion planning.} In practical applications, these methods are time-consuming, thus reducing computational efficiency. To overcome these limitations, it is essential to explore more efficient and intelligent tool path planning strategies. 
	
	In recent years, deep learning techniques, especially neural networks, have been widely used in intelligent manufacturing fields due to their powerful nonlinear approximation capabilities \cite{CNN_2015}. For instance, Marei et al. \cite{Marei_2021} predicted the health state of cutting tools by using transfer learning-based convolutional neural networks (CNN). Kukreja and Pande \cite{OTPCNN} designed a CNN-based model to predict the optimal tool path planning strategy for machining freeform surfaces. Furthermore, Feng et al. \cite{Feng_2024} proposed a real-time method using a B-spline reparameterization network (BRNet) to directly generate tool paths within milliseconds. Additionally, Tang and Yang \cite{Tang_2025} developed a UNet-assisted parameterization method for B-spline surface approximation. Overall, the combination of deep learning techniques and tool path planning methods presents significant potential in modern industry.
	
	This paper follows this research direction and proposes a novel method based on a unified B-spline representation. For an input B-spline surface represented by a control mesh $\boldsymbol{P}\in\mathbb{R}^{3\times (m+1)\times (n+1)}$, where $(m+1)\times (n+1)$ denotes the number of control points for the $3$ components in 3D space. The corresponding stream function is determined by a coefficient matrix $\boldsymbol{D}\in \mathbb{R}^{(\overline{m}+1)\times (\overline{n}+1)}$, where $(\overline{m}+1)\times (\overline{n}+1)$ denotes the number of control coefficients. Thus, the reconstruction task can be formulated as learning a mapping $\mathcal{F}:\boldsymbol{P}\rightarrow \boldsymbol{D}$. The core mathematical technique of this paper is to directly obtain this mapping relationship using deep learning. Specifically, the geodesic gradient-based vector field method \cite{Crane_2017,Zou2021} is adopted to generate the dataset. Then, a comprehensive B-spline surface dataset is constructed, with each sample containing the surface control mesh $\boldsymbol{P}$ and the target stream function coefficient matrix $\boldsymbol{D}$. A U-Net architecture is then trained on this dataset to learn the transformation from input control meshes to output control coefficient matrices. Consequently, for given a new B-spline surface, a proper stream function can be directly reconstructed by the trained U-net, and the corresponding tool paths can be generated as exiting method. {Notably, although the neural network requires initial resources for offline training, the trained model enables efficient online inference on small-scale terminals within milliseconds. This achieves real-time tool path planning that outperform traditional methods. Therefore, the proposed method is computationally efficient in practical scenarios.} In summary, the main contributions of this paper are as follows.
	
	\begin{itemize}
		\item A novel end-to-end Stream Function Reconstruction U-Net (SFRUNet) is proposed to generate global boundary-conformal tool paths for machining B-spline surfaces.
		\item A comprehensive B-spline surface dataset including sample pairs of control mesh tensors and corresponding stream function coefficient matrices is constructed to facilitate network training and validation.
		\item The proposed method significantly improves computational efficiency by reconstructing the stream function in milliseconds with high machining precision comparable to traditional B-spline methods.
	\end{itemize}
	
	Our method has been tested on several examples, with computer simulations and physical machining experiments conducted to verify its effectiveness compared with some other methods. The flowchart of the proposed method, shown in Fig. \ref{fig:flowchart}, will be described in detail in Section \ref{sec3.5}. The rest of this paper is organized as follows: the tool path planning method for B-spline surface based on the geodesic gradient-based vector field and the stream function is introduced in Section \ref{sec2}. The Stream Function Reconstruction U-Net (SFRUNet) is presented in Section \ref{sec3}. The validation of the effectiveness of the proposed method through several examples in comparison with two methods is provided in Section \ref{sec4}, followed by conclusions in Section \ref{sec5}.
	
	\section{Outline of the tool path planning method for B-spline surface based on the geodesic gradient-based vector field and stream function}
	\label{sec2}
	
	Given a design surface $\boldsymbol{S}(u,~v):\Omega\rightarrow\mathbb{R}^3$ and its corresponding vector field $\boldsymbol{V}$, a stream function $\Psi(u,~v): \Omega\rightarrow\mathbb{R}$ is defined over the parameter domain $\Omega$. Tool paths are generated by mapping the iso-curves $\{l_{j}:\{(u, v) \mid \Psi(u, v)=c_{j}\} \mid j=1, 2, \cdots\}$ of $\Psi$ onto the surface. In this framework, the shape of the tool paths is directly determined by $\Psi(u,~v)$. Consequently, the tool path optimization problem is reformulated as the optimization of the stream function $\Psi(u,~v)$. 
	
	Since design surfaces are commonly represented by B-spline surfaces in standard CAD systems, their definition is briefly reviewed in Section \ref{sec2.1}. Section \ref{sec2.2} introduces the calculation of the geodesic gradient-based vector field using the heat method, which is essential for generating smooth, boundary-conformal tool paths. Finally, the reconstruction process of the stream function $\Psi(u,~v)$ is detailed in Section \ref{sec2.3}.
	
	\subsection{B-spline surface}
	\label{sec2.1}
	
	A B-spline surface is a smooth parametric surface defined by a set of control points and a set of B-spline basis functions \cite{NURBS_1995}. The surface is constructed on a parameter domain $\Omega\subset\mathbb{R}^2$ (typically denoted as $u$-$v$) and can be expressed as:
	
	\begin{equation}
		\boldsymbol{S}(u,~v)= \sum_{i=0}^{m} \sum_{j=0}^{n} P_{i,j} N_{i,k}(u) N_{j,l}(v) := \boldsymbol{K}\boldsymbol{P}\boldsymbol{L}^T, 
	\end{equation}
	where $\boldsymbol{K},~\boldsymbol{P},~\boldsymbol{L}$ are defined as follows:
	
	\begin{equation}
		\label{P}
		\begin{cases}
			& \boldsymbol{K} = [N_{0,k}(u),\cdots, N_{i,k}(u),\cdots, N_{m,k}(u)],\\
			& \boldsymbol{L} = [N_{0,l}(v),\cdots, N_{j,l}(v),\cdots, N_{n,l}(v)],\\
			& \boldsymbol{P} = 
			\begin{bmatrix}
				P_{0,0} & P_{0,1} & \cdots & P_{0,n}\\
				P_{1,0} & P_{1,1} & \cdots & P_{1,n}\\
				\vdots & \vdots & \ddots & \vdots \\
				P_{m,0} & P_{m,1} & \cdots & P_{m,n}
			\end{bmatrix}.
		\end{cases}
	\end{equation}
	The elements in $\boldsymbol{K}$, denoted by $N_{i,k}(u)~(0\le i\le m)$, are the $k$-degree B-spline basis functions defined over a non-decreasing knot vector $\boldsymbol{U} = \{u_0,~u_1,~\cdots,~u_{m+k+1}\}$ in the $u$-direction. {These functions are constructed recursively using the De Boor-Cox formula \cite{NURBS_1995}.} Similarly, $N_{j,l}(v)~(0\le j\le n)$ represents the $l$-degree B-spline basis function defined over the knot vector $\boldsymbol{V}= \{v_0,~v_1,~\cdots,~v_{n+l+1}\}$ in the $v$-direction. The terms $(m+1)$ and $(n+1)$ denote the number of control points in the $u$ and $v$ directions, respectively. Since each element $P_{i,j}=[P_{i,j}^{x},~P_{i,j}^{y},~P_{i,j}^{z}]^T \in \mathbb{R}^3$ consists of three coordinate components, $\boldsymbol{P}$ is a tensor of dimension $3\times (m+1)\times (n+1)$, representing the control mesh. In this paper, bicubic B-spline basis functions with quasi-uniform knot vectors defined on the parametric domain $[0,1]^2$ are adopted. Once the number of basis functions is determined, the B-spline surface is uniquely determined by the control mesh $\boldsymbol{P}\in \mathbb{R}^{3\times (m+1)\times (n+1)}$.
	
	\subsection{Calculation of the geodesic gradient-based vector field}
	\label{sec2.2}
	
	Generally, the vector field for tool path generation can be constructed on the design surface based on different criteria, such as maximum machining strip width or other specific design intentions. To ensure smooth, boundary-conformal paths without break points at the boundaries, the heat method \cite{Crane_2017} is utilized to compute a geodesic gradient-based vector field in this paper. This method has proven efficient and robust as it simplifies the geodesic distance computation into the solution of sparse linear systems. 
	
	For given a design B-spline surface, firstly, it is needed be discretized into a triangular mesh via Delaunay triangulation. Then, the calculation of the vector field involves two primary steps: (1) solving the heat equation over a time step $t$, and (2) normalizing the gradient of the heat function. For further details, please refer to \cite{Crane_2017}.
	
	First, we consider the initial heat distribution $H_0$ defined by source points on the boundary. The standard heat equation is formulated as:
	\begin{equation}
		\frac{\partial H}{\partial t}=\Delta H,
	\end{equation}
	where $\Delta$ is the Laplacian-Beltrami operator. By applying a backward Euler time discretization step, the heat distribution $H_t$ at time $t$ is obtained by solving the following linear system: 
	\begin{equation}
		(I-t\Delta)H_t=H_0,
	\end{equation}
	where $I$ denotes the identity operator.
	
	According to Varadhan's formula \cite{Varadhan_1967}, the direction of heat flow over a time period approximates the gradient direction of the geodesic distance function. Therefore, the geodesic gradient-based vector field $\boldsymbol{g}$ is obtained by normalizing the negative gradient of the heat field $H_t$: 
	\begin{equation}
		\boldsymbol{g} = -\frac{\nabla H_t}{\|\nabla H_t\|}.
	\end{equation}
	
	After calculating the geodesic gradient-based direction at each sample point on the design surface, these directions $\boldsymbol{g}$ can subsequently be decomposed as $\boldsymbol{g}=\boldsymbol{S_u}\delta u+\boldsymbol{S_v}\delta v$, where $\boldsymbol{S_u}$ and $\boldsymbol{S_v}$ denote the partial derivatives of $\boldsymbol{S}(u,~v)$ with respect to $u$ and $v$, respectively. As a result, the vector field is represented by the set $\boldsymbol{G}:\{(\delta u,~\delta v)\}$ in the parameter domain $\Omega$.
	
	\subsection{Stream function reconstruction based on the vector field}
	\label{sec2.3}
	
	For the vector field $\boldsymbol{G}$ obtained in Section \ref{sec2.2}, the subsequent task is to reconstruct a stream function $\Psi$ based on $\boldsymbol{G}$. We can formulate this problem as a functional energy minimization model, where the following energy is minimized \cite{Zou2021P}:
	\begin{equation}
		\label{model}
		\min_{\Psi} E_{\rm Geodesic} = \min_{\Psi}\iint_\Omega\|\nabla \Psi-\boldsymbol{G}\|^2 \ \mathrm{d}u\mathrm{d}v.
	\end{equation}
	
	Consistent with the definition of the B-spline surface discussed in Section \ref{sec2.1}, the tensor product B-spline functions are used to represent the stream function $\Psi(u,~v)$ for generating streamlined tool paths, taking advantage of their flexibility and local control capabilities \cite{SunShuoxue2017}. Specifically, the stream function is represented as:
	\begin{equation}
		\label{SF}
		\Psi(u, ~v)= \sum_{i=0}^{\overline{m}} \sum_{j=0}^{\overline{n}} d_{i,j} \overline{N}_{i,p}(u) \overline{N}_{j,q}(v) :=\boldsymbol{M}\boldsymbol{D}\boldsymbol{N}^T,
	\end{equation}
	where $\boldsymbol{M},~\boldsymbol{D},~\boldsymbol{N}$ are defined as:
	\begin{equation}
		\label{D}
		\begin{cases}
			& \boldsymbol{M} = [\overline{N}_{0,p}(u),\cdots, \overline{N}_{i,p}(u),\cdots, \overline{N}_{\overline{m},p}(u)],\\
			& \boldsymbol{N} = [\overline{N}_{0,q}(v),\cdots, \overline{N}_{j,q}(v),\cdots, \overline{N}_{\overline{n},q}(v)],\\
			& \boldsymbol{D} = 
			\begin{bmatrix}
				d_{0,0} & d_{0,1} & \cdots & d_{0,\overline{n}}\\
				d_{1,0} & d_{1,1} & \cdots & d_{1,\overline{n}}\\
				\vdots & \vdots & \ddots & \vdots \\
				d_{\overline{m},0} & d_{\overline{m},1} & \cdots & d_{\overline{m},\overline{n}}
			\end{bmatrix}.
		\end{cases}
	\end{equation}
	Here, $\overline{N}_{i,p}(u)~(0\le i\le \overline{m})$ and $\overline{N}_{j,q}(v)~(0\le j\le \overline{n})$ are $p$-degree and $q$-degree B-spline basis functions defined over the knot vector $\overline{\boldsymbol{U}}= \{\overline{u}_0,~\overline{u}_1,~\cdots,~\overline{u}_{\overline{m}+p+1}\}$ and $\overline{\boldsymbol{V}}= \{\overline{v}_0,~\overline{v}_1,~\cdots,~\overline{v}_{\overline{n}+q+1}\}$, respectively. {The first derivations of the basis functions, $\overline{N}_{i,p}^{\prime}(u)$ and $\overline{N}_{j,q}^{\prime}(v)$ are determined using the standard differentiation formulas for B-splines as detailed in \cite{NURBS_1995}.} The control coefficients $d_{i,j}$ form a $(\overline{m}+1)\times (\overline{n}+1)$ matrix $\boldsymbol{D}$. This paper adopts bicubic B-spline basis functions with quasi-uniform knot vectors defined on the parametric domain $[0,1]^2$. When the number of basis functions is fixed, the stream function is uniquely determined by the control coefficient matrix $\boldsymbol{D}\in \mathbb{R}^{(\overline{m}+1)\times (\overline{n}+1)}$.
	
	For a set of $N_b$ sample points $\{(u_b,~u_b)\}_{b=1}^{N_b}$ with corresponding vectors $\{(\delta u_b,~ \delta v_b)\}_{b=1}^{N_b}$ in the vector field $\boldsymbol{G}$, the Eq. \eqref{model} is approximated by
	\begin{equation}
		\min_{\Psi}\sum_{b=1}^{N_b}\|\nabla\Psi(u_b,~v_b)-(\delta u_b,~ \delta v_b)^T\|^2,
	\end{equation}
	and the corresponding normal equation can be expressed as 
	\begin{equation}
		\label{LS}
		\boldsymbol{A}\boldsymbol{X}=\boldsymbol{B},
	\end{equation}
	where
	\begin{equation*}
		\begin{aligned}
			& \boldsymbol{X} = [d_{0,0},~ d_{0,1},~\cdots,~d_{0,\overline{n}},~d_{1,0},~\cdots,~d_{\overline{m},0},~\cdots,~d_{\overline{m},~\overline{n}}]^T,\\
			& \boldsymbol{A} = (\boldsymbol{A}^u)^T\boldsymbol{A}^u+(\boldsymbol{A}^v)^T\boldsymbol{A}^v,\\
			& \boldsymbol{B} = (\boldsymbol{A}^u)^T\boldsymbol{B}^u+(\boldsymbol{A}^v)^T\boldsymbol{B}^v,
		\end{aligned}
	\end{equation*}
	with
	\begin{equation*}
		\begin{aligned}
			& \boldsymbol{A}^u=[\boldsymbol{a}^u(u_1,~v_1),~\boldsymbol{a}^u(u_2,~v_2),~\cdots,~\boldsymbol{a}^u(u_{N_b},~v_{N_b})]^T,\\
			& \boldsymbol{A}^v=[\boldsymbol{a}^v(u_1,~v_1),~\boldsymbol{a}^v(u_2,~v_2),~\cdots,~\boldsymbol{a}^v(u_{N_b},~v_{N_b})]^T,\\
			& \boldsymbol{B}^u = [\delta u_1,~\delta u_2,~\cdots,~ \delta u_{N_{b}}]^T,\\
			& \boldsymbol{B}^v = [\delta v_1,~\delta v_2,~\cdots,~ \delta v_{N_{b}}]^T.
		\end{aligned}
	\end{equation*}
	Here, the terms $\boldsymbol{a}^u(u,v)$ and $\boldsymbol{a}^v(u,v)$ can be further expressed as:
	\begin{equation*}
		\small
		\begin{aligned}
			& \boldsymbol{a}^u(u,v)=[a_{0,0}^u(u,v), a_{0,1}^u(u,v), \cdots, a_{0,\overline{n}}^u(u,v), a_{1,0}^u(u,v), a_{1,1}^u(u,v), \cdots, a_{\overline{m},0}^u(u,v), \cdots, a_{\overline{m},\overline{n}}^u(u,v)]^T,\\
			& \boldsymbol{a}^v(u,v)=[a_{0,0}^v(u,v), a_{0,1}^v(u,v), \cdots, a_{0,\overline{n}}^v(u,v), a_{1,0}^v(u,v), a_{1,1}^v(u,v), \cdots, a_{\overline{m},0}^v(u,v), \cdots, a_{\overline{m},\overline{n}}^v(u,v)]^T,
		\end{aligned}
	\end{equation*}
	where
	\begin{equation*}
		\begin{aligned}
			& a_{i,j}^u(u,v)=
			\begin{cases}
				-p \overline{N}_{j,q}(v) \frac{\overline{N}_{1,p-1}(u)}{\overline{u}_{1+p} - \overline{u}_1}, & i = 0, \\
				p \overline{N}_{j,q}(v) \left( \frac{\overline{N}_{i,p-1}(u)}{\overline{u}_{i+p} - \overline{u}_i} - \frac{\overline{N}_{i+1,p-1}(u)}{\overline{u}_{i+p+1} - \overline{u}_{i+1}} \right), & i = 1, \cdots, \overline{m} - 1, \\
				p \overline{N}_{j,q}(v) \frac{\overline{N}_{\overline{m},p-1}(u)}{\overline{u}_{\overline{m}+p} - \overline{u}_{\overline{m}}}, & i = \overline{m},
			\end{cases}\\
			& a_{i,j}^v(u,v)=
			\begin{cases}
				-q \overline{N}_{i,p}(u) \frac{\overline{N}_{1,q-1}(v)}{\overline{v}_{1+q} - \overline{v}_1}, & j = 0, \\
				q \overline{N}_{i,p}(u) \left( \frac{\overline{N}_{j,q-1}(v)}{\overline{v}_{j+q} - \overline{v}_j} - \frac{\overline{N}_{j+1,q-1}(v)}{\overline{v}_{j+q+1} - \overline{v}_{j+1}} \right), & j = 1, \dots, \overline{n}-1, \\
				q \overline{N}_{i,p}(u) \frac{\overline{N}_{\overline{n},q-1}(v)}{\overline{v}_{\overline{n}+q} - \overline{v}_{\overline{n}}}, & j = \overline{n},	
			\end{cases}
		\end{aligned}
	\end{equation*}
	$\overline{u}_i$ and $\overline{v}_j$ are the $i$-th and $j$-th knot in the knot vector $\overline{\boldsymbol{U}}$ and $\overline{\boldsymbol{V}}$, respectively.
	
	\begin{figure}[h]
		\centering
		\includegraphics[width=0.9\linewidth]{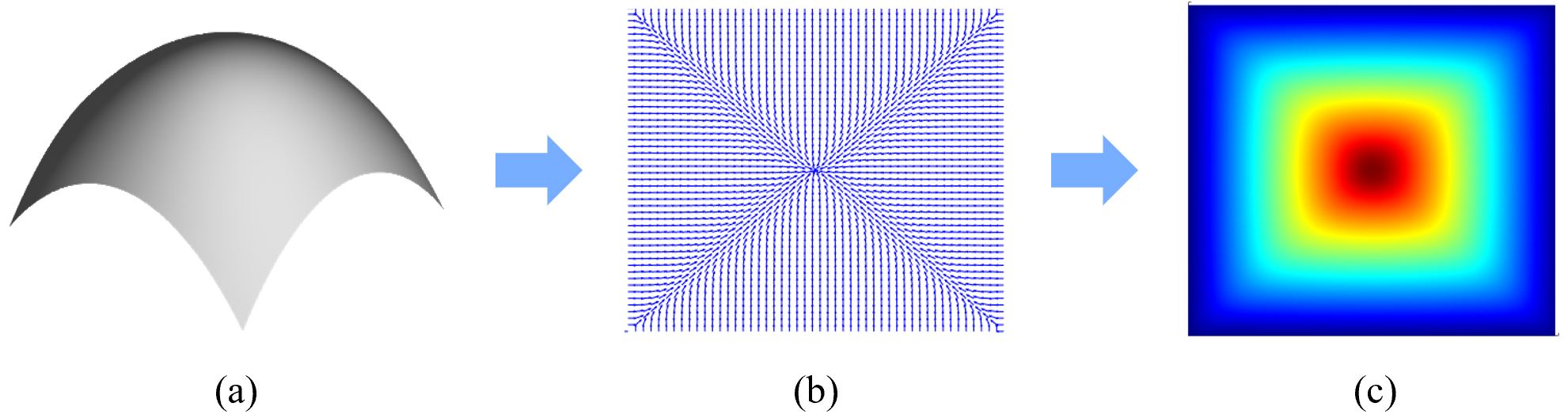}
		\caption{Illustration of the reconstruction of the stream function $\Psi(u, ~v)$ based on a vector field $\boldsymbol{G}$. (a) A given B-spline surface $\boldsymbol{S}(u,~v)$, (b) The corresponding vector field $\boldsymbol{G}$, (c) Reconstructed stream function $\Psi(u, ~v)$.}
		\label{fig:svsf}
	\end{figure}
	
	Eq. \eqref{LS} is an over-determined linear system, which can be solved using the least squares (LS) method to obtain $\boldsymbol{X}$ and subsequently the coefficient matrix $\boldsymbol{D}$. As a result, the stream function $\Psi(u, ~v)$ is obtained by Eq. \eqref{SF}. Generally, the dimension of $\boldsymbol{D}$ depends on the specific application requirements. In this paper, we set it to $18\times 18$ (i.e., $\overline{m}=\overline{n}=17$). Fig. \ref{fig:svsf} illustrates the reconstruction process: given a B-spline surface $\boldsymbol{S}(u, ~v)$ and its corresponding vector field $\boldsymbol{G}$ shown in Figs. \ref{fig:svsf}(a) and \ref{fig:svsf}(b), the reconstructed B-spline stream function $\Psi(u, ~v)$ obtained by Eq. \eqref{model} is shown in Fig. \ref{fig:svsf}(c).
	
	\subsection{Generation of tool paths by the stream function $\Psi(u, ~v)$}
	\label{sec3.4}
	
\begin{figure}[H]
		\centering
		\includegraphics[width=0.8\linewidth]{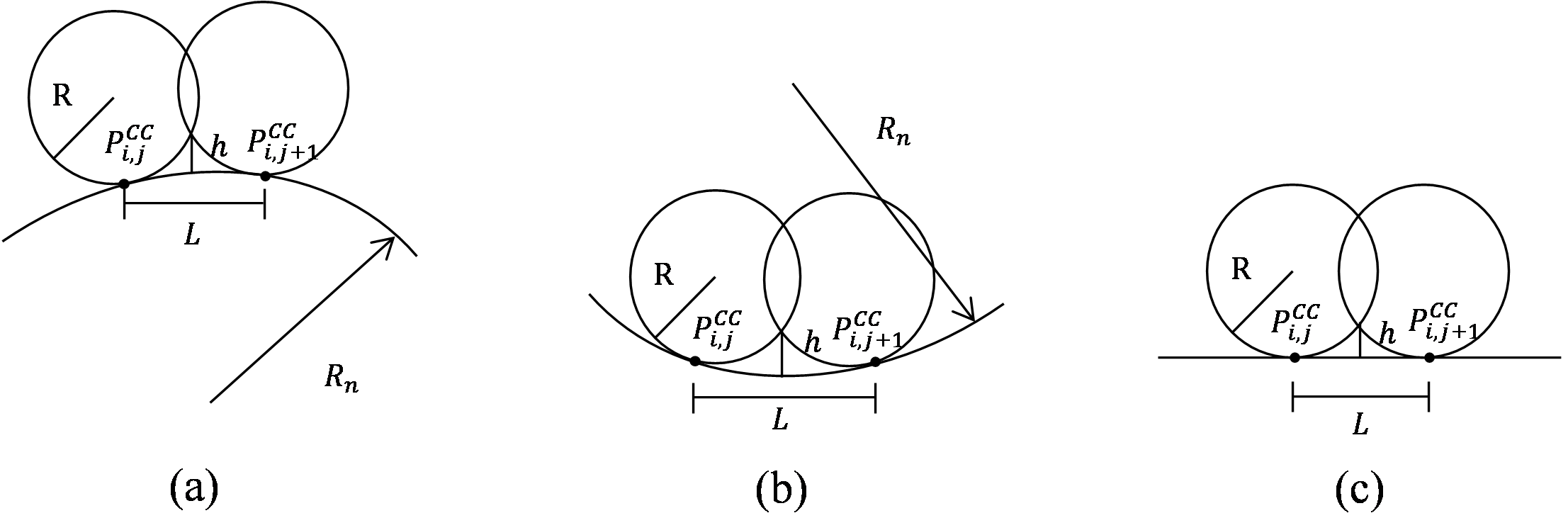}
		\caption{The path interval on three different surfaces: (a) convex surface, (b) concave surface, (c) flat surface.}
		\label{fig:interval}
	\end{figure}

	In this paper, the same method as presented in \cite{SunShuoxue2017,Li_2025,Huang_2025} is utilized to generate the tool paths by the stream function $\Psi(u, ~v)$. For a given B-spline surface, assume that the stream function $\Psi(u, ~v)$ has been obtained by solving Eq. \eqref{model} in Section \ref{sec2.3}. The next step is to generate tool paths by extracting the iso-level curves of $\Psi(u, ~v)$ as streamlines. Consider a cutter contact (CC) point $P_{i,j}^{CC} (i=1,2,\cdots;~ j=1,2,\cdots)$ on the $j$-th path with coordinates $p_{i,j}=(u_{i,j},~v_{i,j})$ in the parameter domain $\Omega$ and its corresponding point $P_{i,j+1}^{CC}$ with coordinates $p_{i,j+1}=(u_{i,j}+\Delta u_{i,j},~v_{i,j}+\Delta v_{i,j})$ on the adjacent $(j+1)$-th path along the gradient direction $\nabla \Psi$. The Taylor expansion of the stream function $\Psi(u, ~v)$ at $p_{i,j}$ states that
	\begin{equation}
		\small
		\label{Taylor}
		\Psi(p_{i,j+1})-\Psi(p_{i,j})=\Psi(u_{i,j}+\Delta u_{i,j},~v_{i,j}+\Delta v_{i,j})-\Psi(u_{i,j},~v_{i,j})=(\nabla \Psi)^T
		\begin{bmatrix}
			\Delta u_{i,j}\\
			\Delta v_{i,j}
		\end{bmatrix}
		+O(\Delta u_{i,j}^2+\Delta v_{i,j}^2).
	\end{equation}
	Since the gradient $\nabla \Psi$ is perpendicular to the feed direction at $p_{i,j}$, we can obtain
	\begin{equation}
		\label{Taylor2}
		|\Psi(p_{i,~j+1})-\Psi(p_{i,~j})|\approx\|\nabla \Psi\|\cdot \sqrt{\Delta u_{i,j}^2+\Delta v_{i,j}^2},
	\end{equation}
	where $\|\nabla\Psi\|$ represents the gradient magnitude of the stream function $\Psi(u, ~v)$. The term $\sqrt{\Delta u_{i,j}^2+\Delta v_{i,j}^2}$ can be evaluated by the path interval $L=\|P_{i,j+1}^{CC}-P_{i,j}^{CC}\|$ in 3D space. Before that, it is necessary to determine the path interval between two adjacent paths with consideration of the scallop height constraints. The scallop height $h$ refers to the thickness of remaining material between two adjacent paths. As illustrate in Fig. \ref{fig:interval} and described in \cite{Review2022}, the relation between $L$ and $h$ for three cases can be expressed as
	\begin{equation}
		\label{L}
		L_{\mathrm{flat}}=2\sqrt{2R_{t}h},~L_{\mathrm{convex}}=\sqrt{\frac{8hR_{t}R_{n}}{R_{n}+R_{t}}},~L_{\mathrm{concave}}=\sqrt{\frac{8hR_{t}R_{n}}{R_{n}-R_{t}}},h\ll R_{n}.
	\end{equation}
	Here, $R_t$ is the curvature radius of the effective cutting profile (e.g., $R_t=R$ for a ball-end mill with radius $R$). $R_n$ denotes the radius of normal curvature in the direction perpendicular to the feed direction. $R_n$ is positive if the surface is convex, negative if it is concave, and zero if it is flat.
	
	In the local coordinate system at the CC point, the parameter increment is calculated as:
	\begin{equation}
		\label{parameterT}
		\begin{bmatrix}
			\Delta u_{i,j}\\
			\Delta v_{i,j}
		\end{bmatrix}
		=
		\begin{bmatrix}
			E & F\\
			F & G
		\end{bmatrix}
		^{-1}
		\begin{bmatrix}
			L\boldsymbol{g}\cdot \boldsymbol{S_u}\\
			L\boldsymbol{g}\cdot \boldsymbol{S_v}
		\end{bmatrix}
		,
	\end{equation}
	where $E,~F$, and $G$ are the coefficients of the first fundamental form of the surface $\boldsymbol{S}(u,~v)$. $\boldsymbol{g}$ denotes the geodesic direction, which is perpendicular to the unit normal vector $\boldsymbol{n}$ and feed direction $\boldsymbol{f}$. By combining Eq. \eqref{Taylor2} and Eq. \eqref{parameterT}, we evaluate the required increment of stream function value at each point $ p_{i,j}$ on the $j$-th streamline $l_j$. To ensure the scallop height constraint is satisfied throughout the entire path, the minimum increment is selected:
	\begin{equation}
		\label{MaxIncrement}
		\Delta\Psi_j = \min_{(u_{i,j},~ v_{i,j}) \in l_j} \left(\|\nabla\Psi\| \cdot \sqrt{\Delta u_{i,j}^2 + \Delta v_{i,j}^2}\right).
	\end{equation}
	{It should be noted that proposed method is also stable in flat regions. Since the stream function is well defined in such regions, its iso-level curves can still be extracted reliably for tool path generation. Furthermore, when the normal curvature is close to zero, the path interval is computed using $L_{\mathrm{flat}} = 2\sqrt{2R_t h}$ in Eq. \eqref{L}, which avoids numerical instability in the curvature-based formulas.} Consequently, the following greedy strategy is utilized to generate global tool paths.
	
	\begin{itemize}
		\item \textbf{Step 1: Initialization.} Select the first streamline $l_1$ as the level set of the minimum value of stream function:
		\begin{align}
			l_1 : \{(u,~ v) \mid \Psi(u,~ v) = \Psi_1 := \min \Psi\}.
		\end{align}
		Set the path counter $j=1$.
		\item \textbf{Step 2: Calculation of the parameter increment.} For the current streamline $l_j$, calculate the smallest increment $\Delta\Psi_j$ using Eq. \eqref{MaxIncrement}.
		\item \textbf{Step 3: Generation of the next streamline.} Defined the next streamline as:
		\begin{align}
			l_{j+1} : \{(u,~ v) \mid \Psi(u,~ v) = \Psi_{j+1} := \Psi_j + \Delta\Psi_j\}.
		\end{align}
		This step ensures that the subsequent streamline follows the streamline corresponding to the value $\Psi_{j+1}$. Set $j = j + 1$.
		\item \textbf{Repeat steps 2 and 3} until the value $\Psi_j$ reaches or exceeds the maximum value of $\Psi(u, ~v)$, i.e., 
		{
			\begin{align}
				\Psi_j \geq \max_{(u,~ v) \in \Omega} (\Psi(u,~ v)).
			\end{align}
		}
		The algorithm terminates and returns a series of streamlines $\{l_k\}_{k=1}^j$.
		\item \textbf{Step 4: Generation of global tool paths.} The final tool paths are obtained by inversely mapping the streamlines $\{l_k\}_{k=1}^j$ onto the surface.
	\end{itemize}
	
	The above procedure is further summarized as follows.
	
	\begin{algorithm}[h]
		\caption{Generation of tool paths by stream function.}
		\label{alg:stream_path}
		\vspace{6pt}
		\SetKwInOut{Input}{~Input}
		\SetKwInOut{Output}{Output}
		\Input{Stream function $\Psi$, scallop height $h$, ball-end mill radius $R$}
		\Output{Set of tool paths on the surface $\boldsymbol{S}(u,~v)$}
		Initialize the first streamline $l_1 : \{(u,~ v) \mid \Psi(u,~ v) = \Psi_1 := \min \Psi\}$, $j = 1$ \;
		\While{$\Psi_j \leq \max(\Psi)$}{
			Calculate the increment $\Delta\Psi_j$ using Eq. \eqref{MaxIncrement} based on $h$ and $R$ \;
			Generate the next streamline $l_{j+1} : \{(u,~ v) \mid \Psi(u,~ v) = \Psi_{j+1} := \Psi_j + \Delta\Psi_j\}$ \;
			$j = j + 1$ \;
		}
		Return a series of streamlines $\{l_k\}_{k=1}^j$ and corresponding tool paths on the surface
	\end{algorithm}
	
	\section{Stream Function Reconstruction U-Net (SFRUNet)}
	\label{sec3}
	As discussed in Section \ref{sec2}, the core mathematical challenge of conventional tool path planning methods is reconstructing a stream function based on a proper vector field. Using the B-spline representation, the design surface $\boldsymbol{S}$ and the corresponding stream function $\Psi$ can be determined uniquely by the control mesh tensor $\boldsymbol{P}$ in Eq. \eqref{P} and the control coefficient matrix $\boldsymbol{D}$ in Eq. \eqref{D}, respectively. Thus, the mathematical problem is to find a good mapping from $\boldsymbol{P}$ to $\boldsymbol{D}$. Traditional methods typically formulate this as a functional energy minimization problem, resulting in high computational costs. To enhance efficiency, deep learning techniques provide a better alternative for rapid stream function reconstruction from the B-spline surface directly. Specifically, a customized U-Net architecture, termed SFRUNet, is developed to predict the control coefficient matrix $\boldsymbol{D}$ of the stream function by mapping the control mesh $\boldsymbol{P}$ of the B-spline surface. The process begins with the construction of a B-spline surface dataset containing various surface geometries. The corresponding stream function control coefficients, derived using the method in Section \ref{sec2.3}, serve as the ground truth for network training. Subsequently, the architecture of the SFRUNet is introduced, followed by the details of the network training procedure. Finally, the stream function $\Psi$ predicted by the trained SFRUNet is utilized to generate the final tool paths.
	
	\subsection{Generation of B-spline surface dataset}
	\label{sec3.1}
	
\begin{figure}[h]
		\centering
		\includegraphics[width=1\linewidth]{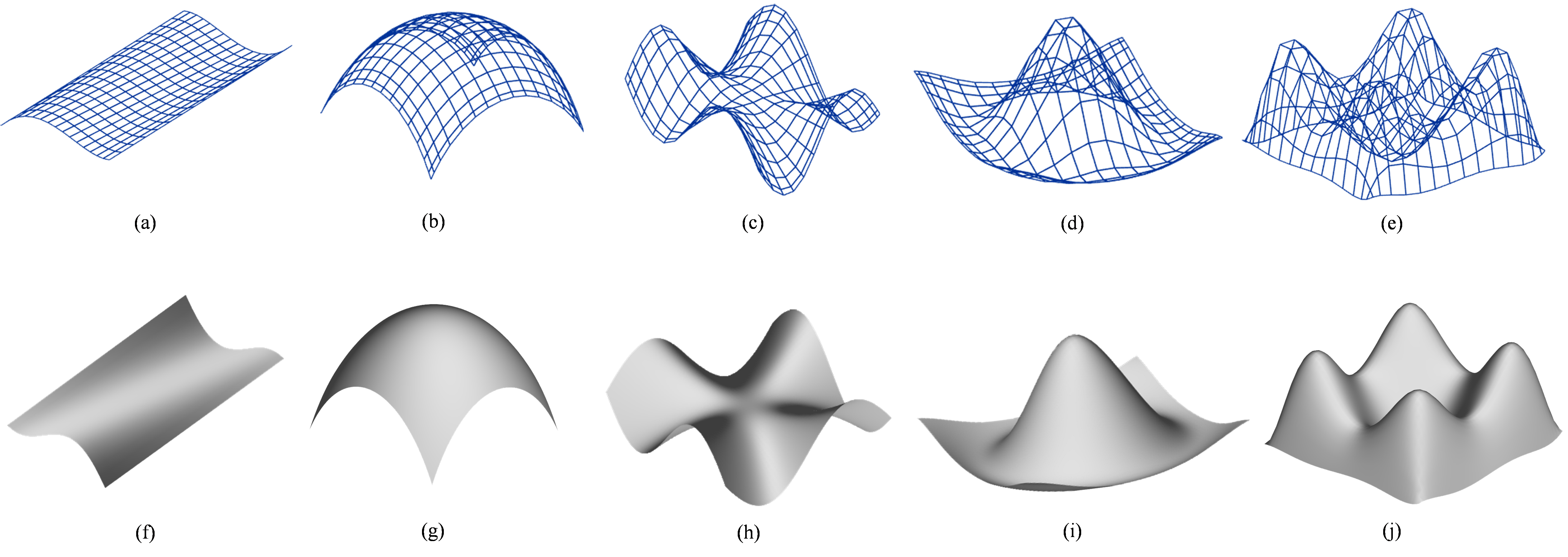}
		\caption{Five types of surfaces in dataset with their control meshes above. (a)-(e) Control meshes, (f)-(j) B-spline surfaces.}
		\label{fig:dataset}
	\end{figure}

	This subsection describes a B-spline surface dataset containing five representative surface types commonly utilized in CAD/CAM systems: (1) ruled, (2) quadratic, (3) saddle, (4) peaked, and (5) tooth model surfaces (see Fig. \ref{fig:dataset}). The first four geometric models are adopted from references \cite{ZCQ2024,Huang_2025,Feng_2024} to serve as examples for performance validation. The tooth model surfaces are derived from a real model of a molar tooth downloaded from the GrabCAD library\footnote{\url{https://grabcad.com/library}}. 
	
	To represent these geometries in B-spline form, initial $16 \times 16$ control meshes are constructed using classical surface fitting approaches \cite{NURBS_1995}. {To further enrich the diversity of the dataset, mesh processing techniques, such as Laplacian smoothing \cite{Mesh_2010}, are applied to the initial control meshes. Various combinations of smoothing ratios and iterations are utilized to generate a set of diverse B-spline surfaces with distinct geometric features (e.g., varying local curvatures) while preserving the same initial topology. Figs. \ref{fig:dataset}(f)-(j) illustrate examples of the five types of B-spline surfaces, with their corresponding control meshes shown in Figs. \ref{fig:dataset}(a)-(e), respectively.}
	
	{Generally, the dimensions of the control mesh and control coefficients are determined by specific application requirements rather than being inherently fixed. In this paper, in order to demonstrate the feasibility and effectiveness of the proposed SFRUNet, we set the input B-spline surface control points to $72\times 72$ and the output stream function control coefficients to $18\times 18$. This specific configuration is chosen for the following reasons:
		\begin{itemize}	
			\item \textbf{Enhanced geometric representation}: For complex B-spline surfaces, a higher dimension of control points is necessary to reflect local geometric features. A choice of $72\times 72$ ensures that the dataset contains various surface types with sufficient detail. Conversely, the stream function is utilized to represent a smoother vector field guiding the generation of overall tool paths. Regarding the scale of the issues discussed in this paper, our experiments indicate that the dimension of $18\times 18$ is suitable for the reconstruction of a high-fidelity stream function in the optimization task while maintaining computational efficiency.
			\item \textbf{Improved network learning}: A higher resolution input enables the network to more effectively learn the mapping between the control mesh tensors of the surfaces and the control coefficient matrices of the stream functions. The effectiveness of this resolution pair is further validated by the ablation studies presented in Section \ref{sec4.2}, which will be discussed later.
		\end{itemize}
	}
	
	\begin{figure}[h]
		\centering
		\includegraphics[width=0.5\linewidth]{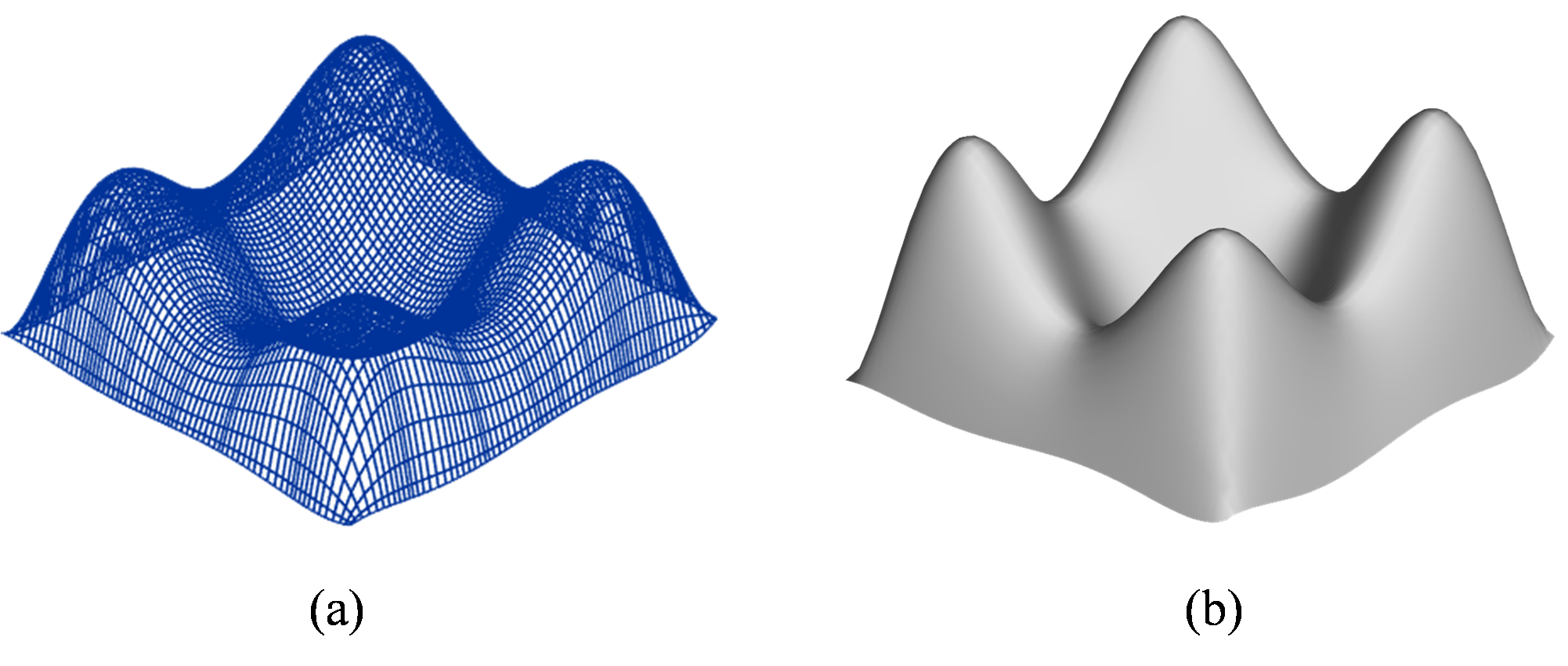}
		\caption{Knot insertion algorithm applied to a B-spline tooth surface. (a) The $72\times 72$ control mesh; (b) The resulting tooth surface.}
		\label{fig:insert}
	\end{figure}
	
	As a result, the original B-spline surface with a $16\times 16$ control mesh needs to be expanded to a $72\times 72$ control mesh by using the knot insertion algorithm \cite{Knot_1985}. That is, we unify all control meshes $\boldsymbol{P}$ to a unified dimension of $3\times 72 \times 72$. For instance, the control mesh of the tooth surface shown in Fig. \ref{fig:dataset}(j) is refined to this dimension, as illustrated in Fig. \ref{fig:insert}. Correspondingly, the stream function control coefficient matrix $\boldsymbol{D}\in \mathbb{R}^{18 \times 18}$ is computed using the methodology in Section \ref{sec2.3} as the network output. Finally, the standardized pairs $(\boldsymbol{P},~\boldsymbol{D})$ of all generated surfaces are compiled to form the comprehensive B-spline surface dataset.
	
	{It should also be noted that our method normalizes the network's input resolution independently of the physical size of the workpiece during the training and prediction process, and recovers to the original scales after prediction. For example, all B-spline surfaces are represented on a unified parameter domain $[0,1]^2$ with control points normalized to $[-1,1]$. Thus, the input dimension of $72\times 72$ consistently captures scale-independent geometric features, regardless of the actual workpiece sizes. Of course, in different applications, the dimensions of input and output resolution should be adjusted according to practical requirements.}

	\subsection{Design of the SFRUNet}
	
	The SFRUNet is designed to learn the relationship between the B-spline surface $\boldsymbol{S}$ and the corresponding stream function $\Psi$. In this paper, a U-Net structure \cite{UNet_2015} is adopted as the backbone, which consists of a contracting path and an expansive path in a symmetric architecture. This specific design has proven effective for extracting multi-scale features, enabling the network to capture both global and local geometric information of the B-spline surfaces. Further details are provided in the following subsections.
	
	\subsubsection{Structure of the SFRUNet}
	
\begin{figure}[h]
		\centering
		\includegraphics[width=1\linewidth]{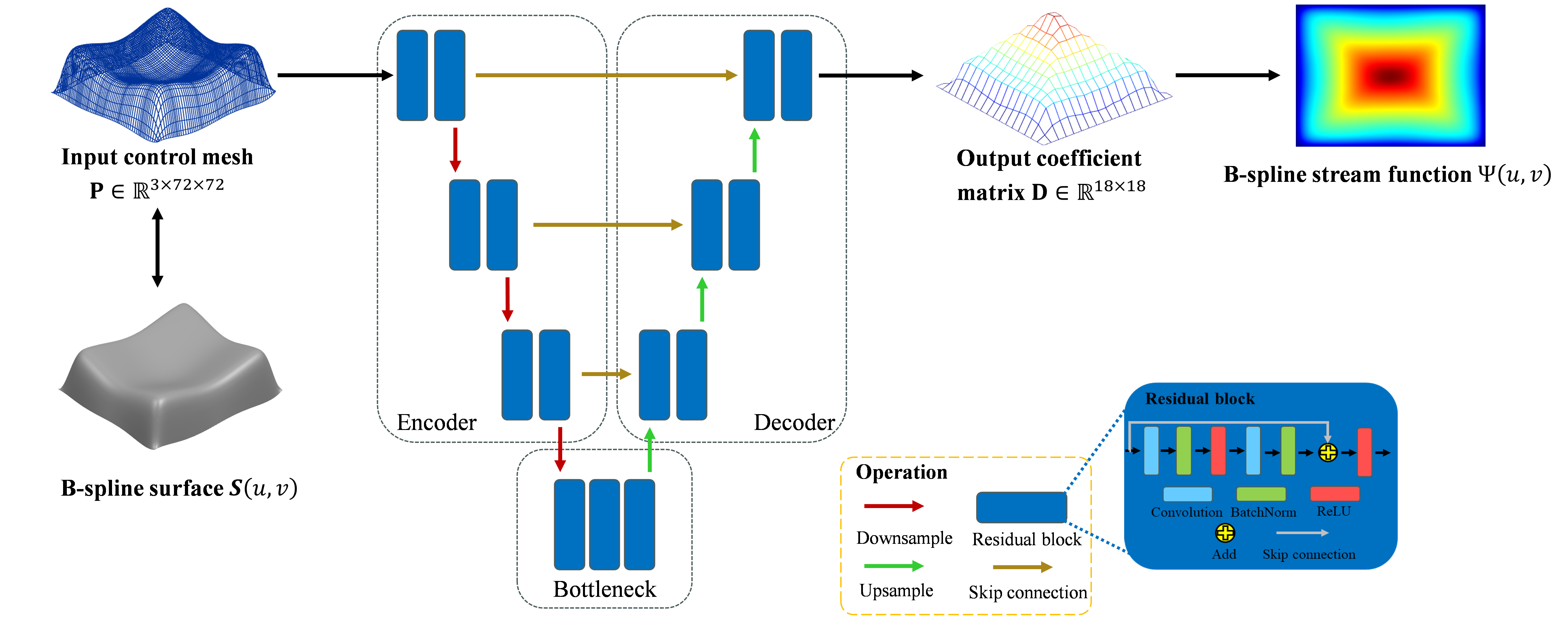}
		\caption{The structure of SFRUNet. The network follows a U-Net structure with residual blocks, designed to infer coefficient matrix $\boldsymbol{D}$ from an input control mesh $\boldsymbol{P}$. Color-coded arrows and blocks represent different operations as defined in the legend.}
		\label{fig:unet}
	\end{figure}

	The structure of the SFRUNet is illustrated in Fig. \ref{fig:unet}. The SFRUNet takes the control mesh of the B-spline surface as input and infers the corresponding control coefficients of the stream function as output $(\boldsymbol{P}\in \mathbb{R}^{3\times 72\times 72} \rightarrow \boldsymbol{D}\in \mathbb{R}^{18 \times 18})$. Both the input and output data are represented as tensors, making them suitable for convolution operations similar to image processing. The network architecture follows a U-shaped design, which consists of three parts: Encoder, Decoder, and Bottleneck \cite{UNet_2015}. The Encoder and Decoder both include three layers with $64,~ 128$, and $256$ channels, respectively. Each layer contains two residual blocks (indicated by dark blue rectangles) \cite{Residual_2016}. The Bottleneck acts as a bridge between the Encoder and Decoder, containing three residual blocks in a single layer with $512$ channels.
	
	As shown in the enlarged view, each residual block consists of two convolution layers, followed by batch normalization (BN, light blue rectangles) and rectified linear unit (ReLU, red rectangles) activation functions. The convolution layers are utilized to extract local features from the input matrix. BN is used to normalize the data in each layer, which helps the network stay stable and converge faster during training. Meanwhile, the ReLU activation function adds non-linearity, allowing the network to learn complex patterns that simple linear models cannot handle. The skip connection (gray arrow) within the residual block acts as a shortcut, ensuring that important information is not lost as the network gets deeper.
	
	Additionally, Maxpool operations (red arrows) are used to downsample the feature maps in the Encoder, while transposed convolutions (green arrows) upsample them in the Decoder. The skip connections (brown arrows) between the Encoder and Decoder are used to recover surface details lost during downsampling, leading to a more precise output. Briefly, the input matrix is processed through multiple layers to extract surface features. The network then uses transposed convolution operations to expand these features back to the original input size. Finally, the expanded features are processed through final convolution layers to match the target output dimension. Consequently, the SFRUNet outputs a control coefficient matrix $\boldsymbol{D}$ to reconstruct the stream function $\Psi$. In Fig. \ref{fig:unet}, the matrix $\boldsymbol{D}$ is shown as a control mesh corresponding to the quasi-uniform knots in $[0,1]^2$.

	\subsubsection{Loss function}
	\label{LF}
	
	Given a B-spline control mesh, let $\boldsymbol{D}_{\rm true}$ represent the ground-truth control coefficient matrix of the corresponding stream function, and $\boldsymbol{D}_{\rm pred}$ denote the predicted matrix generated by the network. Due to the local support property of B-spline functions, surface values near the boundaries are determined by fewer control coefficients than those in the interior. This may lead to unstable predictions for these boundary coefficients. To improve overall prediction accuracy, a weighted loss function \cite{Feng_2024} is utilized to assign higher importance to boundary control coefficients:
	\begin{equation}
		\mathcal{L}=\frac{1}{(\overline{m}+1) (\overline{n}+1)}\sum_{i=0}^{\overline{m}}\sum_{j=0}^{\overline{n}}\omega_{i,j}|\boldsymbol{D}_{\rm true}^{i,j}-\boldsymbol{D}_{\rm pred}^{i,j}|,
	\end{equation}
	where the weight factors $\omega_{i,j}$ are defined as:
	$$
	\omega_{i,j}=
	\begin{cases}
		4, & \text{if}~~ i\in\{0,~\overline{m}\}~~\text{or}~~ j\in\{0,~\overline{n}\},\\
		2, & \text{if}~~ i\in\{1,~\overline{m}-1\}~~\text{or}~~ j\in\{1,~\overline{n}-1\},\\
		1, & \text{otherwise}.
	\end{cases}
	$$
	Specifically, the weights for boundary, near-boundary, and internal control coefficients are set to $4$, $2$, and $1$, respectively.
	
	\subsection{Network training}
	
	The SFRUNet is trained end-to-end to learn the transformation from B-spline surfaces to their corresponding stream functions. Some training parameters such as batch size and learning rate are determined based on prior experience. The specific training details are introduced as follows.
	\begin{itemize}
		\item \textbf{Training setup}: The SFRUNet is implemented using the PyTorch framework and trained on a single GPU. The cuDNN library \cite{cuDNN_2014} is utilized to optimize the convolution operations, thereby accelerating the training process. The loss function defined in Section \ref{LF} is employed to minimize the discrepancy between the predicted and ground-truth stream function coefficient matrices.
		
		\item \textbf{Dataset and batch size}: {The dataset contains a total of $25000$ samples. Specifically, $5000$ distinct B-spline surfaces are generated for each of the five representative types by applying the aforementioned mesh processing techniques to the initial control meshes, as described in Section \ref{sec3.1}.} Each sample includes a control mesh with the dimension of $3\times 72\times 72$ and the target stream function coefficient matrix with the dimension of $18\times 18$. To improve convergence stability, the value of input control points are normalized to $[-1,1]$, and the target coefficient matrices are scaled to the range of $[0,1]$.  
		{The dataset is split into training, validation, and test sets at a ratio of $7:2:1$, as usual learning methods. This partition ensures that each specific surface belongs to only one set. Consequently, The test set does not contain samples repeated in the training set and validation set. The training set is used for network optimization, while the validation set is utilized to adjust hyperparameters and prevent overfitting. All the final results are obtained from the test set.}
		The batch size is set to $64$ to facilitate the optimizer in escaping local minima as well as to ensure that the GPU memory bandwidth is fully utilized for faster training iterations \cite{Batch_2016}.
		
		\item \textbf{Optimizer and learning rate scheduler}: The Adam optimizer \cite{Adam_2015} is used with an initial learning rate of $0.002$. If the validation loss does not decrease for $15$ training epochs, the learning rate is reduced by a factor of $0.5$.
		
		\item \textbf{Early stopping strategy}: The training process is scheduled for a maximum of $1000$ epochs. Nevertheless, an early stopping strategy \cite{Early_1998} with a patience of $55$ epochs is applied to prevent overfitting. The model weights achieving the minimum loss are continuously updated and saved as the optimal parameters for subsequent evaluation and tool path generation.	
	\end{itemize}
	
	Given an input control mesh $\boldsymbol{P}$ from the test set, the output coefficient matrix $\boldsymbol{D}$ is obtained by the trained SFRUNet to represent the stream function $\Psi$. As a result, tool paths are then generated on the surface using Algorithm \ref{alg:stream_path}.
	
	{\textbf{Remark 1}: It is essential to distinguish the offline training cost from the online inference efficiency. Despite the significant initial resources required for offline training, the trained SFRUNet enables millisecond-level inference on small-scale terminals, ensuring high computational efficiency in practical applications.}
	
	\subsection{Summary of the proposed method}
	\label{sec3.5}
	
	The flowchart of the proposed method is briefly represented in Fig. \ref{fig:flowchart} with the main steps outlined as follows:
	\begin{itemize}
		\item \textbf{Step 1: Preparation of the B-spline surface dataset.} Various types of B-spline surfaces are given, and corresponding stream functions are calculated by using the methodology in Section \ref{sec2} to construct the dataset, with a tooth model used for illustration in Figs. \ref{fig:flowchart}(a) and \ref{fig:flowchart}(b).
		\item \textbf{Step 2: Construction and training of the neural network.} A Stream Function Reconstruction U-Net (SFRUNet) is developed to learn the mapping relationship between B-spline surfaces and their corresponding stream function by end-to-end training, as shown in Fig. \ref{fig:flowchart}(c).
		\item \textbf{Step 3: Generation of tool paths via the predicted stream function.} After training, the SFRUNet is used to predict stream functions for the test surfaces. Streamlines are then extracted in the parameter domain by iso-level curves of the stream function and inversely mapped onto the surface to generate tool paths using Algorithm~\ref{alg:stream_path}, as shown in Figs. \ref{fig:flowchart}(d) and \ref{fig:flowchart}(e).
		\item \textbf{Step 4: Simulation and physical machining validation.} The generated tool paths are simulated in UG software and further validated through physical machining experiments to verify the effectiveness of the proposed method, as shown in Fig. \ref{fig:flowchart}(f) and \ref{fig:flowchart}(g).
	\end{itemize}
	
	\begin{figure}[h]
		\centering
		\includegraphics[width=0.5\linewidth]{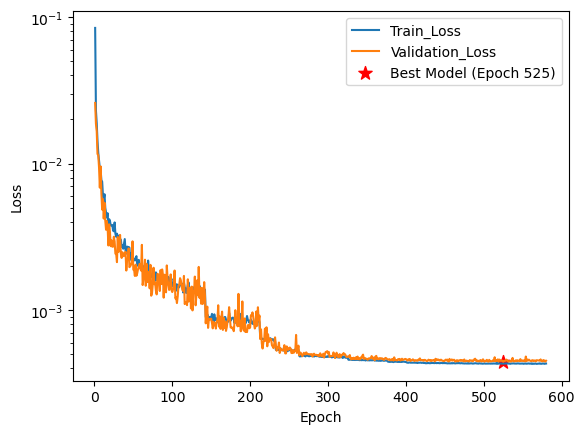}
		\caption{{Loss curve of the SFRUNet.}}
		\label{fig:losscurve}
	\end{figure}
	
	\section{Implementation and Experiments}
	\label{sec4}
	
	The proposed method is implemented in Python on a desktop with Intel Core Ultra $9$ CPU and Nvidia RTX $5090$ GPU. The training process of the SFRUNet is early stopped at epoch$=580$, and the loss curve is illustrated in Fig \ref{fig:losscurve}. The optimal SFRUNet is captured at epoch$=525$ with a minimum validation loss of $4.4\times 10^{-4}$, indicated by the red star. This trained network is then utilized to predicted the control coefficient matrix of the stream function for all surfaces in the test set. 
	
	{{
			\subsection{Evaluation metrics}
			\label{sec4.1}
			Given the input B-spline control mesh $\boldsymbol{P}$, the predicted control coefficient matrix $\boldsymbol{D}_{\rm pred}$ representing the predicted stream function $\Psi_{\rm pred}$, and the ground-truth control coefficient matrix $\boldsymbol{D}_{\rm true}$ of the corresponding stream function $\Psi_{\rm true}$, we evaluate the performance of SFRUNet with the following rigorous metrics.
			\begin{itemize}
				\item \textbf{Mean Squared Error of the control coefficient matrix} (${\rm{MSE}_{\boldsymbol{D}}}$). We first evaluate the Mean Squared Error (MSE) of the control coefficient matrix to quantify the numerical deviation of the proposed SFRUNet:
				\begin{equation}
					{\rm{MSE}_{\boldsymbol{D}}} = \frac{1}{(\bar{m}+1)(\bar{n}+1)} \sum_{i=0}^{\bar{m}} \sum_{j=0}^{\bar{n}} \left\| \boldsymbol{D}_{\text{true}}^{i,j} - \boldsymbol{D}_{\text{pred}}^{i,j} \right\|^2.
				\end{equation}
				\item \textbf{MSE of the reconstructed stream function} $({\rm{MSE}_{\Psi}})$. We also evaluate the MSE of  the reconstructed stream function to assess its functional fidelity:
				\begin{equation}
					{\rm{MSE}_{\Psi}}=\frac{1}{(M+1)(N+1)}\sum_{i=0}^{M}\sum_{j=0}^{N}|\Psi_{\rm true}(u_i,~v_j)-\Psi_{\rm pred}(u_i,~v_j)|^2,
				\end{equation}
				where $M+1$ and $N+1$ denote the number of sampling points along the $u$ and $v$ directions in the parameter domain, respectively, and $(u_i,~v_j)$ represents the $(i,j)$-th sampling point.
				\item \textbf{Vector field alignment error} ($E_\theta$). In addition, we evaluate the vector field alignment error to measure the angular deviation between the predicted and ground-truth vector fields:
				\begin{equation}
					E_{\theta} = \frac{1}{(M+1)(N+1)} \sum_{i=0}^{M} \sum_{j=0}^{N} \arccos \left( \frac{\nabla \Psi_{\rm{pred}}(u_i,~ v_j) \cdot \nabla \Psi_{\rm{true}}(u_i,~ v_j)}{|\nabla \Psi_{\rm{pred}}(u_i,~ v_j)| \cdot |\nabla \Psi_{\rm{true}}(u_i,~ v_j)|} \right).
				\end{equation}
			\end{itemize}
	}}
	
	{{
			\subsection{Ablation studies}
			\label{sec4.2}
			An ablation study was conducted to investigate the contribution of different components of the proposed SFRUNet, including the network architecture, the weighted loss function, and the input/output resolutions. The experimental setup is as follows:
			\begin{itemize}
				\item \textbf{SFRUNet}: The proposed SFRUNet with all modules included.
				\item \textbf{w/o Skip Connection}: The skip connections between the encoder and the decoder are removed when training the neural network.
				\item \textbf{w/o Weighted Loss Function}: The weighted loss function is replaced by a standard loss function that treats all control coefficients equally.
				\item \textbf{Different resolution settings}: Six combinations of input and output resolutions are tested to analyze the effect of resolution configurations. Specifically, the input resolutions are set to $18 \times 18\times 3$, $36 \times 36\times 3$, and $72 \times 72\times 3$, while the output resolutions are set to $18 \times 18$ and $36 \times 36$, respectively.
				\item \textbf{Baseline Convolutional Neural Network (CNN)}: A deep CNN is used to validate the architectural design of SFRUNet. Configured with the same input and output resolutions ($72^2 \to 18^2$) as SFRUNet, this network consists of four convolutional stages with stride-2 downsampling and channels increasing from 64 to 512, followed by two fully connected layers with $1024$ and $324$ units, respectively. This network serves as a baseline to demonstrate the advantages of the U-Net structure in stream function reconstruction.
			\end{itemize}
			
			All models were evaluated on the same test set using the mean values of the metrics defined in Section \ref{sec4.1}. The ablation study results, summarized in Table \ref{tab:ablation}, demonstrate that the full SFRUNet achieves the best performance, particularly in stream function reconstruction and vector field alignment. Removing the skip connections or the weighted loss function leads to a consistent decline across all metrics, indicating that both components contribute to improved reconstruction accuracy. Regarding the resolution configurations, increasing the input resolution from $18^2$ to $72^2$ reduces both $\rm{MSE}_{\boldsymbol{D}}$ and $\rm{MSE}_{\Psi}$. Although the $72^2\to 36^2$ configuration yields a slightly lower $\rm{MSE}_{\boldsymbol{D}}$,  the proposed SFRUNet ($72^2\to 18^2$) performs better in both $\rm{MSE}_{\Psi}$ and $E_{\theta}$, indicating better reconstruction fidelity. Furthermore, SFRUNet significantly outperforms the baseline CNN by several orders of magnitude, confirming the advantage of the U-Net architecture in capturing multi-scale features. Overall, these findings validate the effectiveness of our design choices for high-fidelity stream function reconstruction.
			
			\begin{table}[h]
				\centering
				\caption{Statistics of ablation studies.}
				\label{tab:ablation}
				
				\begin{tabular}{lccc}
					\toprule
					\textbf{Model} & $\mathrm{MSE}_{\boldsymbol{D}}$ & $\mathrm{MSE}_{\Psi}$ & $E_{\theta}$ (rad) \\ 
					\midrule
					SFRUNet (Res: $72^2 \to 18^2$) & ${1.5063 \times 10^{-6}}$ & ${1.3191 \times 10^{-6}}$ & $0.0048$ \\
					w/o Skip Connection & $1.5451 \times 10^{-6}$ & $1.3476 \times 10^{-6}$ & $0.0050$ \\
					w/o Weighted Loss   & $1.5356 \times 10^{-6}$ & $1.3444 \times 10^{-6}$ & $0.0049$ \\ 
					Res: $18^2 \to 18^2$ & $1.2272 \times 10^{-4}$ & $1.3157 \times 10^{-4}$ & $0.0078$ \\
					Res: $18^2 \to 36^2$ & $8.9408 \times 10^{-4}$ & $7.4586 \times 10^{-4}$ & $0.0091$ \\
					Res: $36^2 \to 18^2$ & $1.0283 \times 10^{-4}$ & $1.0872 \times 10^{-4}$ & $0.0068$ \\
					Res: $36^2 \to 36^2$ & $7.2283 \times 10^{-5}$ & $3.2319 \times 10^{-5}$ & $0.0065$ \\
					Res: $72^2 \to 36^2$ & $1.4021 \times 10^{-6}$ & $1.4145 \times 10^{-6}$ & $0.0055$ \\ 
					Baseline-CNN         & $4.1777 \times 10^{-2}$ & $3.9301 \times 10^{-3}$ & $0.1186$ \\ \bottomrule
				\end{tabular}
			\end{table}
	}}
	
	\subsection{Computation of the quality of the tool paths} 
	
\begin{figure}[h]
		\centering
		\includegraphics[width=0.9\linewidth]{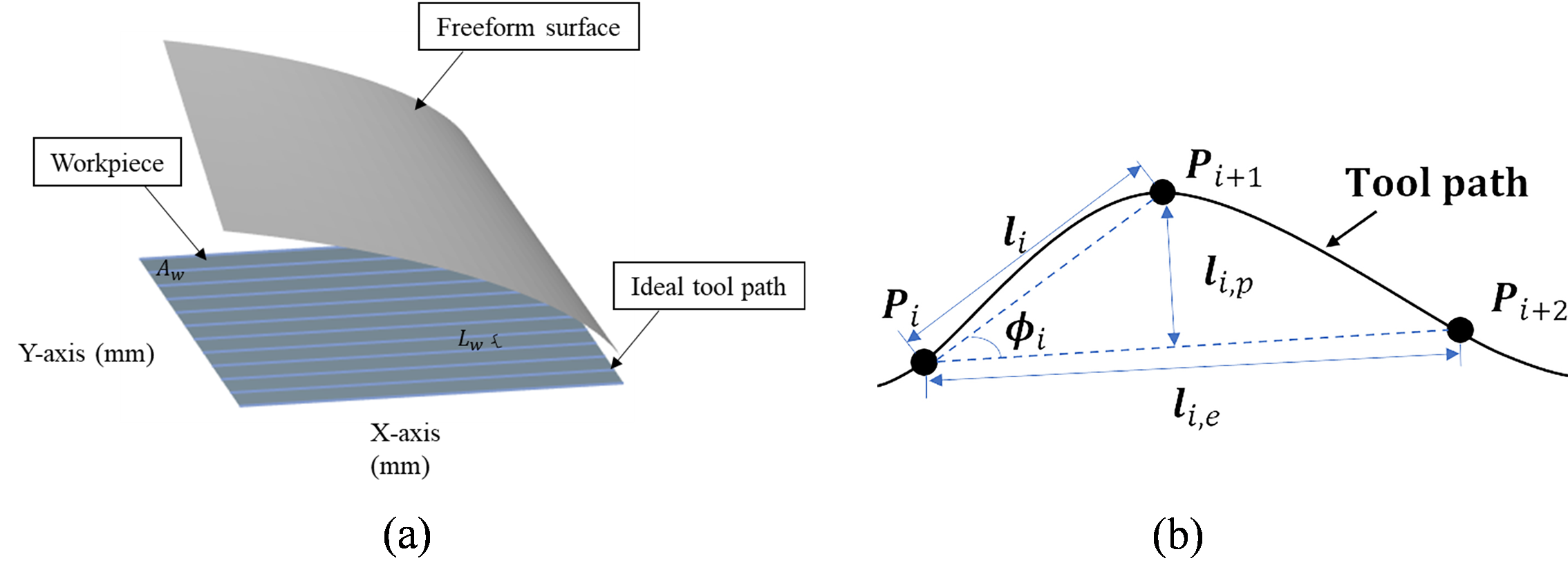}
		\caption{A description of two scores $(S_2,~ S_3)$. (a) illustration of the tool path length score $S_2$, (b) Definition of chord height ratio $C$.}
		\label{fig:score}
	\end{figure}

	To evaluate the quality of the generated tool paths, three key criteria are considered: surface finish, tool path length, and smoothness. Accordingly, three scores, including average scallop score ($S_1$), tool path length score ($S_2$), and tool path smoothness score ($S_3$), are derived to quantify path quality \cite{OTPCNN,Li_2025}. In all cases, higher scores for $S_1$, $S_2$, and $S_3$ indicate better performance. The specific computation procedures are provided below.
	\begin{itemize}
		\item \textbf{Average scallop score ($S_1$):} The score $S_1$ measures the closeness of the average scallop height $\overline{h}$ to the predefined scallop height threshold $h_0$. It is defined as:
		\begin{equation} 
			S_1 = 1 - \frac{|h_0 - \overline{h}|}{h_0},\quad S_1 \in [0,1].
		\end{equation}
		
		\item \textbf{Tool path length score ($S_2$):} The score $S_2$ represents the normalized tool path length. It is calculated by dividing the total tool path length by the minimum ideal length \cite{OTPCNN}, i.e., 
		\begin{equation} 
			S_2 = \frac{A_w}{L_w L_p}.
		\end{equation}
		Fig. \ref{fig:score} illustrates the definition of ideal tool path length, where $A_w$ is the surface area of workpiece, $L_w$ is the maximum path interval on the projected domain, and $L_p$ is the total tool path length.
		
		\item \textbf{Tool path smoothness score ($S_3$):} {The score $S_3$ evaluates the local abruptness of the generated tool paths. Since any abrupt change in the path direction can lead to variations in feed velocity and cutting forces, frequent acceleration and deceleration reduce the average feed rate and increase machining time. Consequently, such abruptness severely affects both machining quality and efficiency. Additionally, it may lead to accelerated tool wear and higher loads on the machine tool's feed drives \cite{OTPCNN}. Therefore, this metric is essential for assessing the kinematic suitability of the tool paths. It is calculated by the normalized average chord height ratio, i.e.,}
		\begin{equation} 
			S_3 = 1 - C, \quad C = \frac{\sum_{i=0}^{m} \frac{l_i}{l_{i,e}} |\sin (\phi_i)|}{m}, 
		\end{equation}
		where $m$ is the total number of tool path segments, $l_i$ is the distance between $P_i$ and $P_{i+1}$, and $l_{i,e}$ is the distance between $P_i$ and $P_{i+2}$. The angle $\phi_i$ represents the deviation between adjacent segments $l_i$ and $l_{i,e}$. Fig. \ref{fig:score}(b) illustrates an example of a convex turn in the tool path.
	\end{itemize}
	
	In the next subsection, these three scores serve as evaluation metrics to compare the path quality of different methods.

	\subsection{Numerical experiments}
	\label{sec4.4}
	{In this subsection, three representative surfaces are selected from the test set to evaluate the feasibility of the proposed tool path generation method. Three baseline approaches, specifically the B-spline stream function method, the CNN-based method, and the Iso-SBG method \cite{Liang2020}, are adopted for comparison to demonstrate the effectiveness of the proposed method.} The machining parameters are set as follows: a ball-end mill with a radius of $R_t=4$ mm, a scallop height threshold set to $h_0=0.1$ mm for Examples 1 and 2, and $h_0=0.2$ mm for Example 3.  All numerical simulations for tool path generation by different methods are performed in MATLAB.
	
	\subsubsection{Example 1}
	
\begin{figure}[H]
		\centering
		\includegraphics[width=0.9\linewidth]{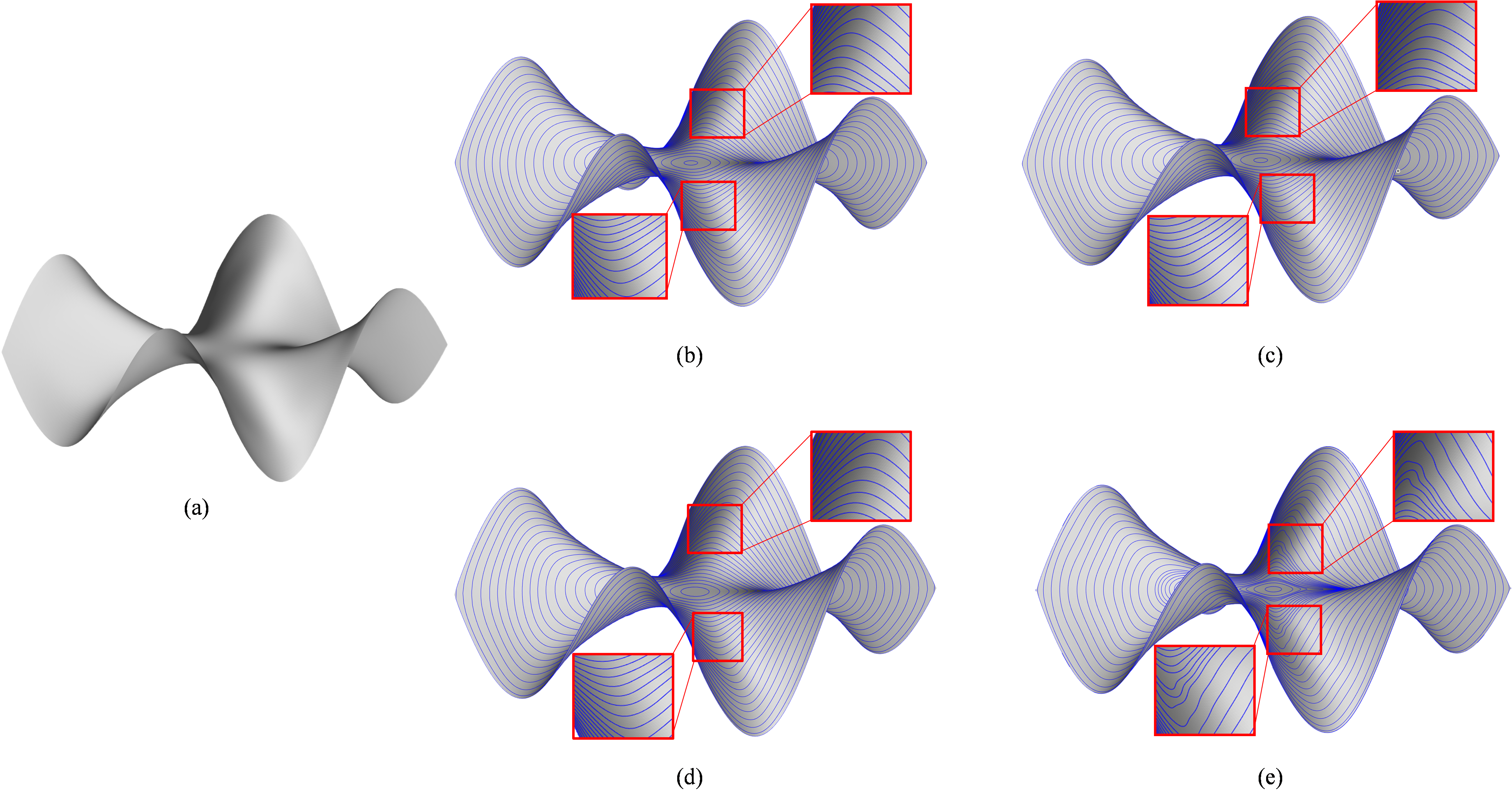}
		\caption{Tool paths on the saddle surface for different methods. (a) a saddle surface, (b) proposed method, (c) B-spline method, (d) CNN-based method, (e) Iso-SBG method.}
		\label{fig:saddle}
	\end{figure}

	A saddle surface with dimensions $60 \times 60 \times 40$ mm, as shown in Fig. \ref{fig:saddle}(a), is selected as a test surface to illustrate the feasibility of the proposed tool path generation method. Table \ref{Table1} lists the computation time (Runtime$1$) for the stream function reconstruction process, and the total time (Runtime$2$) including the time for generation of tool paths. To ensure a fair comparison, the B-spline method is implemented with the same Degrees of Freedom (DOF) of $18\times 18=324$. As evidenced by the data in Table \ref{Table1}, the computation time of the proposed method to reconstruct the stream function is a mere $0.004$ second, while that of the B-spline method is approximately $11.49$ second, representing a speedup of over three orders of magnitude. Regarding the Iso-SBG method, we use the MATLAB Parallel Computing Toolbox to minimize its computation time. Despite such hardware-level acceleration, the Iso-SBG method still requires a computational cost of $14.51$ second due to the inherent complexity of graph-based shortest-path searching. Consequently, the proposed method demonstrates significant improvements in computational efficiency compared to conventional approaches.
	
	Fig. \ref{fig:saddle}(b) illustrates the tool paths generated by the proposed method. For comparison, the B-spline is applied to the same surface using the same machining parameters, with results shown in Fig. \ref{fig:saddle}(c). It can be seen that the paths obtained by the proposed method are highly consistent with those of the B-spline method. {Fig. \ref{fig:saddle}(d) and Fig. \ref{fig:saddle}(e) show the tool paths obtained using the CNN-based method and the Iso-SBG method, respectively. As shown by magnified views in Fig. \ref{fig:saddle}(e), the tool paths generated by this method inevitably retain twisted shapes near the center, leading to uneven distribution of path interval. In contrast, the proposed method can generate paths with a more uniform distribution.}
	
	{Table \ref{Table1} lists three metrics defined in Section \ref{sec4.1} for evaluating the performance for stream function reconstruction among learning-based methods. Its shows that the proposed method achieves better accuracy than the CNN-base method, confirming its capability in capturing multi-scale features for high-fidelity stream function reconstruction. Table \ref{Table1} also lists the three scores $(S_1,~S_2,~S_3)$ for all four methods in Example 1. It shows that the proposed method generates tool paths comparable to those of the B-spline method, and performs better than the CNN-based method and the Iso-SBG method in terms of all three metrics.} Specifically, regarding the average scallop height ($S_1$), the proposed method obtained a score of $0.5311$, which is nearly identical to the B-spline method's score of $0.5301$. {In comparison, the CNN-based method and the Iso-SBG method scored significantly lower, confirming that our method ensures a more consistent scallop height.} As for the total path length ($S_2$), our approach obtained a score of $0.4298$, which is consistent with the score of the B-spline method ($0.4295$). {The CNN-based method and the Iso-SBG method obtained scores of $0.4155$ and $0.3745$, respectively.} This indicates that the proposed method can effectively generate tool paths with minimized total length. {In terms of path smoothness ($S_3$), the proposed method demonstrates better performance ($0.9973$) over the CNN-based method ($0.9863$) and the Iso-SBG method ($0.9783$).}

	\subsubsection{Example 2}
	
\begin{figure}[h]
		\centering
		\includegraphics[width=1\linewidth]{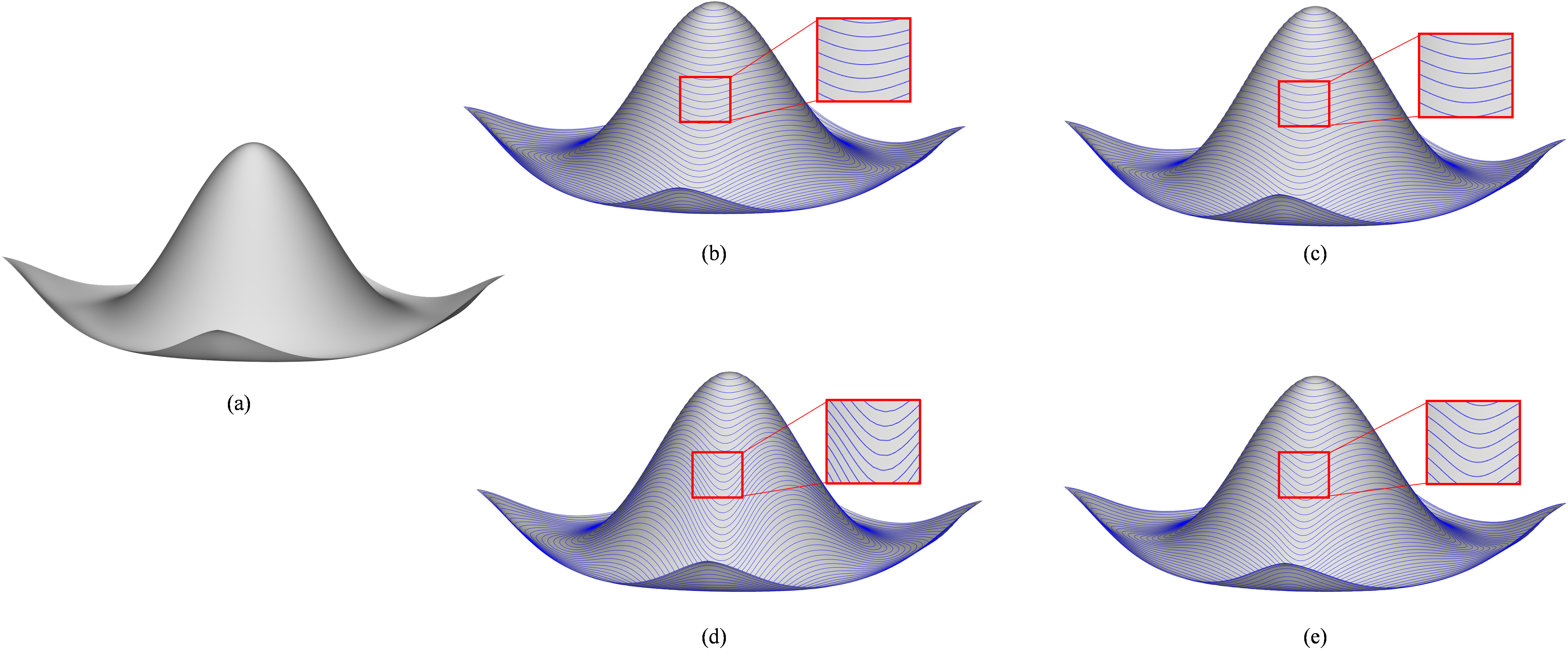}
		\caption{Tool paths on the peak-shaped surface for different methods. (a) a peak-shaped surface, (b) proposed method, (c) B-spline method, (d) CNN-based method, (e) Iso-SBG method.}
		\label{fig:peak}
	\end{figure}

	A peak-shaped surface with dimensions $100 \times 100 \times 43$ mm, as shown in Fig. \ref{fig:peak}(a), is used to validate the effectiveness of the proposed method. Table \ref{Table1} records the computation time for the stream function reconstruction process between different approaches. The proposed method demonstrates a significant improvement in computational efficiency, with a reduction of about $99.97$\% and $99.98$\% in computation time compared to the B-spline method and the Iso-SBG method, respectively. 
	
	{Fig. \ref{fig:peak}(b)-\ref{fig:peak}(e) show the tool paths generated by the proposed method, the B-spline method, the CNN-based method, and the Iso-SBG method, respectively.} We can see that the distribution of the tool paths generated by the proposed method is consistent with those generated by the B-spline method. {Furthermore, The proposed method provides a better path smoothness than the CNN-based method and the Iso-SBG method.} 
	
	\begin{table}[H]
		\scriptsize
		\setlength{\tabcolsep}{2pt}
		\caption{Comparison between different methods for three examples (Bold values indicate that the values are better than others, where Runtime$1$ is only for the stream function reconstruction, and Runtime$2$ includes the time for generation of tool paths).}
		\centering
		{
			{\begin{tabular}{ccccccccccccc} \toprule	
					\makecell[c]{Surface \\ model} & Method & ${\rm{MSE}_{\boldsymbol{D}}}$ & $\rm{MSE}_{\Psi}$ & $E_\theta$ & $\bar{h}$(mm) & $L_p$(mm) & $C$ & $S_1$ & $S_2$ & $S_3$ & \makecell[c]{Runtime$1$ \\ (second)} & \makecell[c]{Runtime$2$ \\ (second)}\\
					\midrule
					& Proposed & $2.81\times 10^{-8}$ & $2.04\times 10^{-8}$ & 0.0045 & 0.0531 & 4693.50 & 0.0027 & \textbf{0.5311} & \textbf{0.4298} & \textbf{0.9973} & {0.0040} & \textbf{1.23}\\
					Fig. \ref{fig:saddle}(a) & B-spline & - & - & - & 0.0530 & 4696.49 & 0.0027 & 0.5301 & 0.4295 & 0.9973 & 11.49 & 12.75 \\
					& CNN & $4.66\times 10^{-4}$ & $3.26\times 10^{-4}$ & 0.0657 & 0.0505 & 4854.86 & 0.0132 & 0.5046 & 0.4155 & 0.9868 & \textbf{0.0010} & 1.86\\
					& Iso-SBG & - & - & - & 0.0443 & 5386.07 & 0.0217 & 0.4432 & 0.3745 & 0.9783 & 14.51 & 16.24\\		
					\midrule
					& Proposed & $2.75\times 10^{-8}$ & $1.84\times 10^{-8}$ & 0.0026 & 0.0513 & 10294.28 & 0.0014 & 0.5125 & \textbf{0.5443} & \textbf{0.9986} & {0.0030} & \textbf{2.88} \\
					Fig. \ref{fig:peak}(a) & B-spline & - & - & - & 0.0513 & 10294.81 & 0.0014 & \textbf{0.5131} & 0.5443 & 0.9986 & 11.53 & 14.44  \\
					& CNN & $4.88\times 10^{-3}$ & $5.55\times 10^{-3}$ & 0.1478 & 0.0507 & 10458.63 & 0.0107 & 0.5066 & 0.5358 & 0.9893 & \textbf{0.0010} & 3.79\\
					& Iso-SBG & - & - & - & 0.0495 & 10631.29 & 0.0131 & 0.4953 & 0.5271 & 0.9869 & 12.61 & 15.67 \\
					\midrule
					& Proposed & $2.60\times 10^{-8}$ & $1.51\times 10^{-8}$ & 0.0019 & 0.1061 & 8389.75 & 0.0067 & \textbf{0.5307} & \textbf{0.5147} & \textbf{0.9933} & {0.0020} & \textbf{1.86} \\
					Fig. \ref{fig:tooth}(a) & B-spline & - & - & - & 0.1061 & 8390.74 & 0.0067 & 0.5306 & 0.5146 & 0.9933 & 11.74 & 13.39  \\
					& CNN & $6.84\times 10^{-3}$ & $6.67\times 10^{-3}$ & 0.1115 & 0.0987 & 8647.19 & 0.0085 & 0.4934 & 0.4993 & 0.9914 & \textbf{0.0010} & 2.96\\
					& Iso-SBG & - & - & - & 0.0915 & 8930.37 & 0.0139 & 0.4576 & 0.4835 & 0.9861 & 12.60 & 16.59\\
					\bottomrule
			\end{tabular}}
		}
		\label{Table1}
	\end{table}
	
	{Table \ref{Table1} lists the evaluation metrics defined in Section \ref{sec4.1} for the learning-based methods in example 2. Consistent with Example 1, the proposed method outperforms the CNN-based method in high-fidelity stream function reconstruction. Table \ref{Table1} also lists the three scores $(S_1,~S_2,~S_3)$ for the four methods. Similar to Example 1, it shows that the proposed method can obtain similar results to the B-spline method, and perform better than the CNN-based method and the Iso-SBG method in all three metrics: average scallop height, total path length, and path smoothness.}

	\subsubsection{Example 3}
	\label{sec4.2.3}
	
\begin{figure}[h]
		\centering
		\includegraphics[width=1\linewidth]{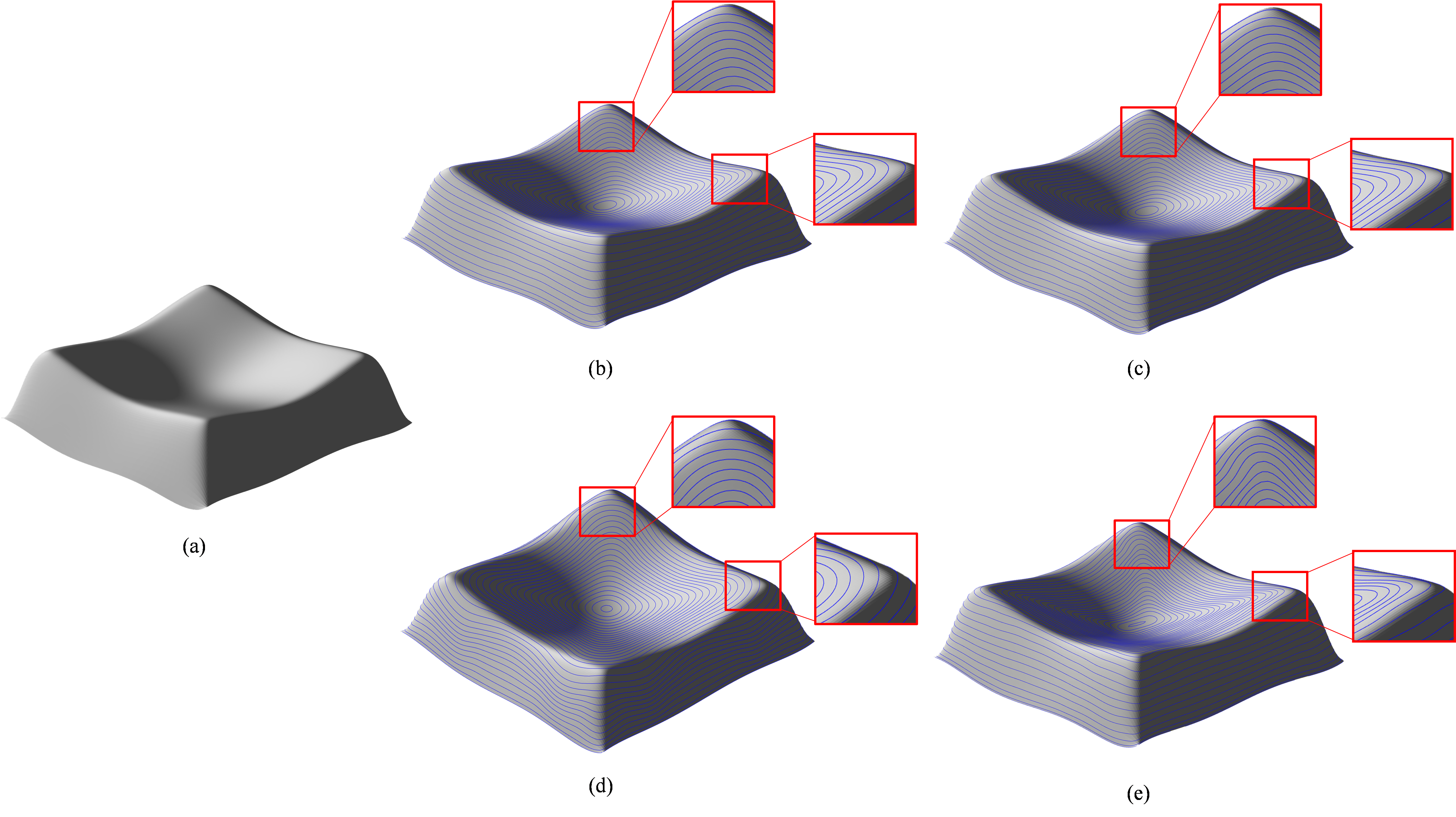}
		\caption{Tool paths on the tooth surface for different methods. (a) a tooth surface, (b) proposed method, (c) B-spline method, (d) CNN-based method, (e) Iso-SBG method.}
		\label{fig:tooth}
	\end{figure}

	A tooth surface ($115 \times 95 \times 30$ mm) is utilized to demonstrate the performance of the proposed method, as shown in Fig. \ref{fig:tooth}(a). Table \ref{Table1} presents the computation times for stream function reconstruction across different methods. Consistent with the the previous two examples, the results indicate that the proposed method substantially improves computational efficiency compared to the B-spline and the Iso-SBG method.
	
	{Fig. \ref{fig:tooth}(b)-\ref{fig:tooth}(e) show the tool paths generated by the four methods.} It is obvious that the results obtained by the proposed method are consistent with those of the B-spline method, thereby verifying its effectiveness. {Furthermore, the enlarged view shows that the tool paths generated by the proposed method exhibit a more uniform distribution than those produced by the CNN-based method and the Iso-SBG method.}
	
	{Table \ref{Table1} lists the three scores $(S_1,~S_2,~S_3)$ for the four methods in Example 3. The data further confirm that the proposed method generates tool paths similar to those of the B-spline method, while outperforming the CNN-based method and the Iso-SBG method across all three metrics.}
	
	In summary, the proposed method enables efficient stream function reconstruction within a few milliseconds, creating tool paths that outperform existing techniques in both machining quality and efficiency.
	
	{
		\subsection{Generalization to practical CAD models}
		
		In this subsection, four representative surfaces with different geometric characteristics are presented as unseen geometries to validate the generalization ability of the proposed SFRUNet, as shown in Fig. \ref{fig:generalization}(a)-(d). These surfaces are derived from four practical CAD models, including a bicycle seat, a magic mouse, a pillow, and a propeller, which were sourced from the GrabCAD library to ensure the diversity of geometries encountered in practical applications. Without expanding the training dataset or retraining the SFRUNet, these surfaces are represented by $3\times 72\times 72$ control mesh tensors as input, and the corresponding $18\times 18$ control coefficient matrices are predicted by our model. For the machining parameters, the scallop height threshold is set to $0.2$ mm, and the radius of the ball-end cutter is set to $4$ mm.
		
		The tool paths inferred by the proposed SFRUNet for these surfaces are shown in Fig. \ref{fig:generalization}(e)-(h). For comparison, the corresponding tool paths generated by the B-spline method are shown in Fig. \ref{fig:generalization}(i)-(l). Note that the physical size of the propeller shown in Fig. \ref{fig:generalization}(d) is larger than that of the other examples; therefore, the generated tool paths are denser under the same machining parameters. Fig. \ref{fig:generalization} illustrates that the tool paths generated by SFRUNet are boundary-conformal and generally consistent with those produced by the traditional method, demonstrating the good generalization ability of the proposed method on unseen practical CAD models.
		
		\begin{figure}[h]
			\centering
			\includegraphics[width=1\linewidth]{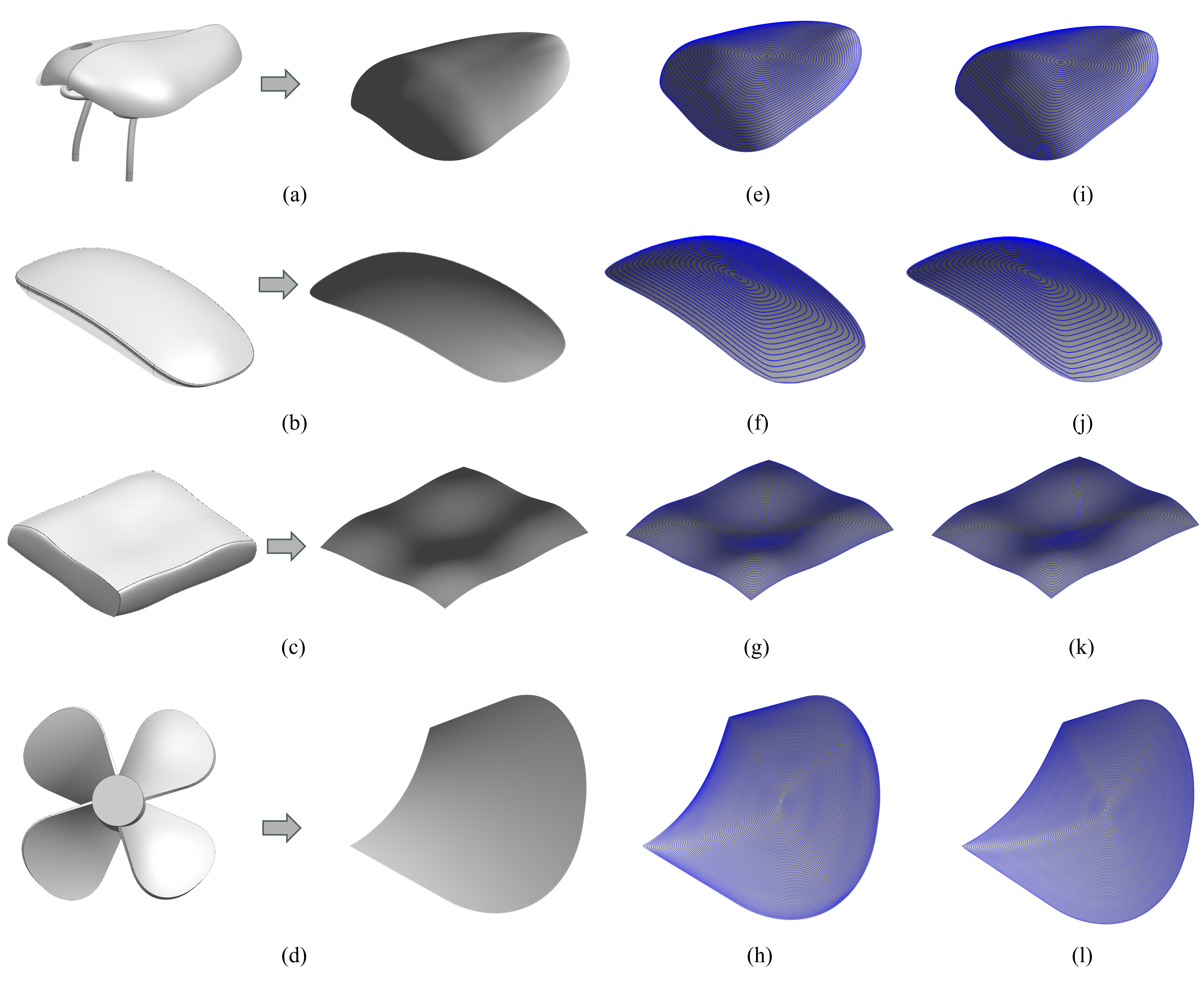}
			\caption{Generalization results on four representative surfaces derived from practical CAD models. (a)-(d) Representative surfaces with different geometric characteristics, (e)-(h) Tool paths inferred by the proposed SFRUNet, (i)-(l) Tool paths generated by the B-spline method.}
			\label{fig:generalization}
		\end{figure}
		
		Table \ref{Table2} lists the evaluation metrics and the three scores defined in Section \ref{sec4.1} and Section \ref{sec4.2}, respectively. Unlike traditional methods that require solving large sparse linear systems for every geometry, the proposed method utilizes a U-Net to learn the implicit mapping between the input control meshes and the output stream function coefficient matrices. By replacing numerical solvers with direct inference of the network, our method demonstrates the potential to outperform traditional methods in terms of tool path quality. For the bicycle seat surface shown in Fig. \ref{fig:generalization}(a), our method performs better than the traditional method in all three metrics. Regarding the magic mouse surface shown in Fig. \ref{fig:generalization}(b), our method obtains better scores in total path length ($S_2$) and path smoothness ($S_3$). Although the average scallop height ($S_1$) is slightly lower, it remains satisfactory from a machining perspective. For the pillow surface and the propeller surface shown in Fig. \ref{fig:generalization}(c) and (d), our method shows better performance in both average scallop height ($S_1$) and path smoothness ($S_3$). Notably, in all these cases, our method consistently achieves higher path smoothness ($S_3$), which is essential for the machining process.
		
		Additionally, Table \ref{Table2} records the computation time (Runtime$1$) for the stream function reconstruction process, and the total time (Runtime$2$) including the time for generation of tool paths. As evidenced by the data in Table \ref{Table2}, our method significantly improves computational efficiency while maintaining good machining accuracy for unseen practical CAD models. We believe this novel learning-based approach is valuable for industrial applications, particularly for real-time path planning.	
	}
	
	\begin{table}[h]
		\scriptsize
		\setlength{\tabcolsep}{2pt}
		\caption{Performance comparison on four practical CAD models for generalization validation (Bold values indicate that the values are better than others, where Runtime$1$ is only for the stream function reconstruction, and Runtime$2$ includes the time for generation of tool paths).}
		\centering
		{
			{\begin{tabular}{ccccccccccccc} \toprule	
					\makecell[c]{Practical \\ CAD models} & Method & ${\rm{MSE}_{\boldsymbol{D}}}$ & $\rm{MSE}_{\Psi}$ & $E_\theta$ & $\bar{h}$(mm) & $L_p$(mm) & $C$ & $S_1$ & $S_2$ & $S_3$ & \makecell[c]{Runtime$1$ \\ (second)} & \makecell[c]{Runtime$2$ \\ (second)}\\
					\midrule
					& Proposed & $5.08\times 10^{-4}$ & $4.37\times 10^{-4}$ & 0.1347 & 0.1250 & 10979.26 & 0.0066 & \textbf{0.6251} & \textbf{0.8191} & \textbf{0.9934} & \textbf{0.0020} & \textbf{2.37}  \\
					Fig. \ref{fig:generalization}(a) & B-spline & - & - & - & 0.1242 & 11012.28 & 0.0067 & {0.6210} & {0.8166} & 0.9933 & 15.06 & 17.46 \\
					\midrule
					& Proposed & $2.45\times 10^{-4}$ & $1.70\times 10^{-4}$ & 0.1059 & 0.1174 & 3685.41 & 0.0069 & 0.5870 & \textbf{0.6822} & \textbf{0.9931} & \textbf{0.0020} & \textbf{0.85} \\
					Fig. \ref{fig:generalization}(b) & B-spline & - & - & - & 0.1208 & 3724.52 & 0.0071 & \textbf{0.6039} & 0.6750 & 0.9929 & 10.27 & 11.26\\
					\midrule
					& Proposed & $8.55\times 10^{-4}$ & $7.43\times 10^{-4}$ & 0.1797 & 0.0502 & 9018.90 & 0.0068 & \textbf{0.5016} & 0.6673 & \textbf{0.9932} & \textbf{0.0020} & \textbf{1.95} \\
					Fig. \ref{fig:generalization}(c) & B-spline & - & - & - & 0.0496 & 8861.19 & 0.0072 & 0.4964 & \textbf{0.6792} & 0.9928 & 13.67 & 15.53 \\
					\midrule
					& Proposed & $4.06\times 10^{-4}$ & $3.58\times 10^{-4}$ & 0.1247 & 0.1015 & 43525.38 & 0.0063 & \textbf{0.5075} & 0.5549 & \textbf{0.9937} & \textbf{0.0020} & \textbf{8.57} \\
					Fig. \ref{fig:generalization}(d) & B-spline & - & - & - & 0.0987 & 42697.25 & 0.0071 & {0.4934} & \textbf{0.5600} & 0.9929 & 54.67 & 62.94 \\
					\bottomrule
			\end{tabular}}
		}
		\label{Table2}
	\end{table}
	
	\subsection{Physical experiments}
	
\begin{figure}[h]
		\centering
		\includegraphics[width=1\linewidth]{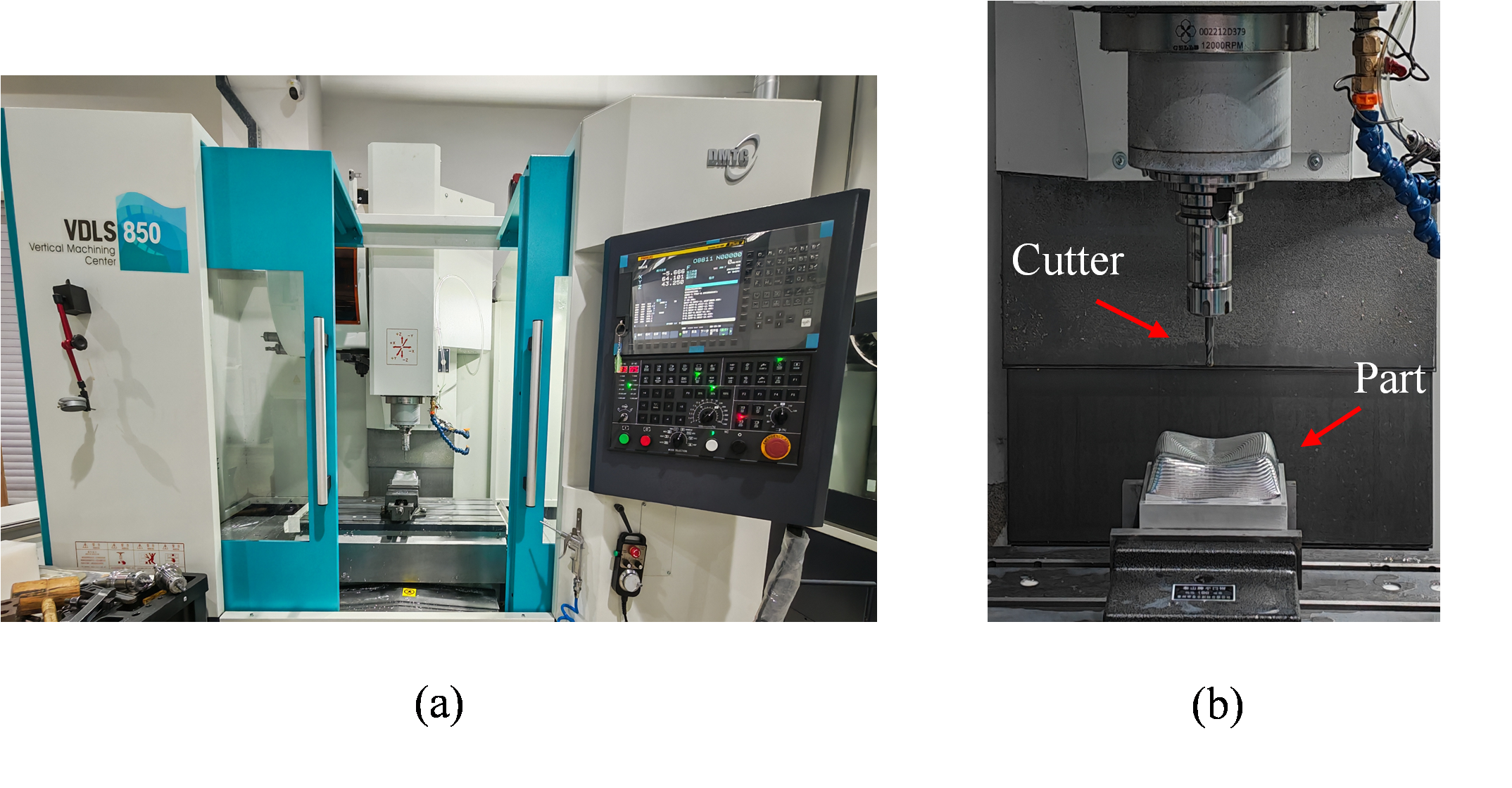}
		\caption{Machining experiment. (a) Three-axis CNC machine tool, VDLS 850, (b) Machining the tooth surface.}
		\label{fig:setup}
	\end{figure}

	A physical machining experiment was applied to further verify the effectiveness of the proposed method. The tooth surface described in Section \ref{sec4.2.3} was selected as the test model. The scallop height restriction was set to $0.2$ mm, and the radius of the ball-end cutter was 4 mm, consistent with the parameters used in the numerical simulations. A cubic block made of aluminum alloy 6061 with dimensions of $125 \times 110 \times 55$ mm was utilized for the experiment. The machining process was performed on a three-axis machine tool (VDLS 850) in the machining laboratory, as shown in Fig. \ref{fig:setup}(a). Most of the excessive material was rapidly removed using rough tool paths designed in UG software. Subsequently, the workpiece was further finished using the proposed tool paths to obtain the desired surface form, as shown in Fig. \ref{fig:setup}(b). The spindle speed and feed rate were set to $8000$ rpm and $2000$ mm/min, respectively.
	
\begin{figure}[h]
		\centering
		\includegraphics[width=1\linewidth]{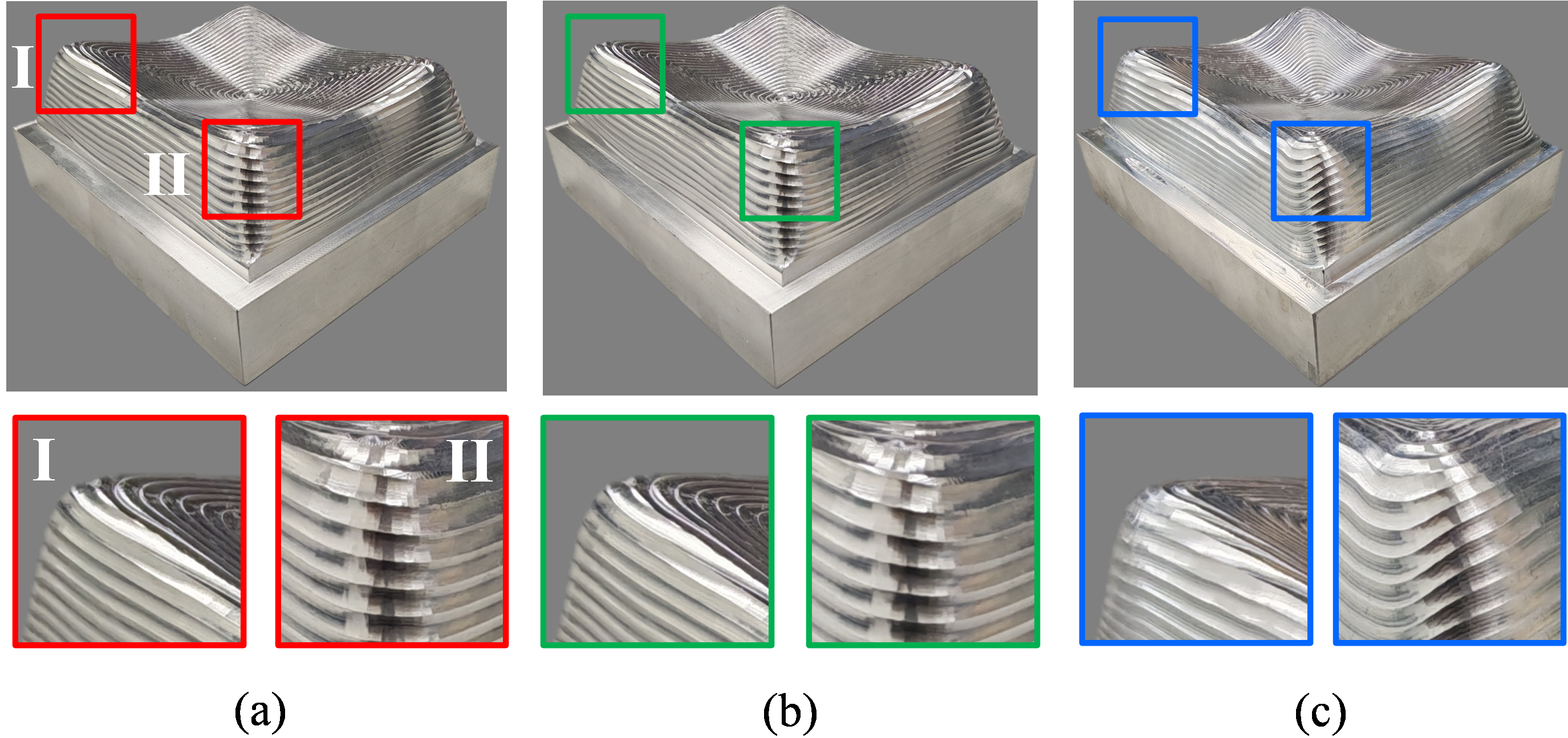}
		\caption{The comparison machining results of the proposed method, the B-spline method, and the Iso-SBG method applied for a tooth model. (a) machined surface by using the proposed method, (b) machined surface by using the B-spline method, (c) machined surface using the Iso-SBG based tool paths.}
		\label{fig:realmachining}
	\end{figure}

	{Figs. \ref{fig:realmachining}(a) and (b) display the finished surfaces processed by the proposed method and the B-spline method, respectively. To clearly illustrate the morphology of the machined surface, locally magnified views are utilized. These images demonstrate that the machined result of the proposed method is comparable to that of the B-spline method. The corresponding tool paths remain conformal to the boundaries and cover the entire surface without unnecessary tool lift.} This allows the cutter to pass through even the corner areas at a high feed rate, resulting in a continuous and smooth tool mark texture. Furthermore, the machined surface quality meets the pre-set scallop height restriction. In contrast, the surface machined using Iso-SBG-based paths (Fig. \ref{fig:realmachining}(b)) exhibits noticeable sharp corners in specific regions. These unexpected features lead to non-smooth tool motion, which reduces both machining efficiency and final surface quality. The physical results confirm the feasibility of the proposed method in practical manufacturing scenarios.
	
	{
		\subsection{Discussion}
		\label{sec4.7}
		The experimental results indicate that the proposed method can efficiently generate boundary-conformal tool paths that are generally consistent with those produced by the traditional B-spline method. { The core contribution of this work is the development of a unified framework that integrates spline approximation, operator learning, and heat method-based tool path planning. By formulating tool path planning as an operator learning problem directly between spline spaces, this approach introduces a new paradigm for tool path planning in CNC machining. A major advantage of the proposed method is that, using only a proper training dataset generated by the traditional target method, it achieves high learning accuracy and good generalization ability across diverse geometries without requiring additional algorithms.} Both numerical and machining experiments validate its effectiveness, demonstrating its potential for real-time planning in industrial applications. The experiments further indicate that stream function reconstruction errors are closely related to the final tool path quality. {Furthermore, the results confirm the good generalization capability of the proposed method on unseen practical CAD models and its potential to outperform traditional approaches in terms of tool path quality.}
	}
	{\section{Conclusion and future work}}
	\label{sec5}
	
	This paper presents a novel tool path planning method for machining B-spline surfaces using a deep learning technique. Using the method of tool path generation by corresponding stream functions and representing the design surfaces and stream functions by tensor product B-spline functions, respectively, the core task is to find a good mapping between the control mesh tensors of the surfaces and the control coefficient matrices of the stream functions by the U-Net. The main works are summarized as follows: (1) constructing a B-spline surface dataset which contains various types of B-spline surfaces with their corresponding stream functions generated by the geodesic gradient-based vector field method; (2) presenting a Stream Function Reconstruction U-Net (SFRUNet) to learn the mapping relationship between the control meshes of the input B-spline surfaces and the corresponding control coefficient matrix of the output stream functions. Compared to traditional methods, the proposed method can obtain the stream function within a few milliseconds, thus significantly improving the computational efficiency. Additionally, this approach generates smooth, boundary-conformal tool paths that achieve high machining quality and efficiency compared to some existing tool path planning methods. Both numerical and physical machining experiments verify the effectiveness of the proposed method.
	
	{Regarding the future work, we will focus on the following aspects. First, the current method mainly learns from inputs and outputs with fixed sizes, we will investigate more flexible network architectures that can adapt to varying input/output resolutions without requiring repeated retraining. Second, this paper only considers the use of the heat method to generate stream functions as the learning target for the neural network. In fact, there are other methods for generating stream functions. The tool paths derived from stream functions generated by different methods have different machining qualities. Therefore, we will comprehensively consider multiple methods to construct the training dataset, so as to train a better neural network to further improve the quality of the tool paths. Meanwhile, expanding the dataset and applying the method to complex CAD models and industrial data will also be an important direction for future work.
	
	\section*{Acknowledgment}
	
	This work was supported by the National Natural Science Foundation of China (No. 12271079, 12494552, 12494550), the National Key Research and Development Program of China (No. 2020YFA0713702).

	\bibliographystyle{elsarticle-num}

\begin{thebibliography}{00}
		\bibitem{Fundamentals_1993} Hoschek, J., and Lasser, D., Fundamentals of Computer Aided Geometric Design, A. K. Peters, Wellesley, MA, USA, 1993.
		
		\bibitem{NURBS_1995} Piegl, L., and Tiller, W., The NURBS Book, Springer-Verlag, Berlin, Germany, 1995.
		
		\bibitem{ISOP} Loney, G. C., and Ozsoy, T. M., NC Machining of Free Form Surfaces, Computer-Aided Design, 1987, 19(2): 85–90. \url{https://doi.org/10.1016/s0010-4485(87)80050-7}.
		
		\bibitem{ISOPLANAR} Feng, H. Y., and Teng, Z., Iso-Planar Piecewise Linear NC Tool Path Generation from Discrete Measured Data Points, Computer-Aided Design, 2005, 37(1): 55–64. \url{https://doi.org/10.1016/j.cad.2004.04.001}.
		
		\bibitem{ISOSH} Suresh, K., and Yang, D. C. H., Constant Scallop-Height Machining of Free-Form Surfaces, ASME Journal of Engineering for Industry, 1994, 116(2): 253–259. \url{https://doi.org/10.1115/1.2901938}.
		
		\bibitem{ISOSH1996} Lin, R. S., and Koren, Y., Efficient Tool-Path Planning for Machining Free-Form Surfaces, ASME Journal of Engineering for Industry, 1996, 118(1): 20–28. \url{https://doi.org/10.1115/1.2803642}.
		
		
		\bibitem{Lasemi2010} Lasemi, A., Xue, D., and Gu, P., Recent Development in CNC Machining of Freeform Surfaces: A State-of-the-art Review, Computer-Aided Design, 2010, 42(7): 641–654. \url{https://doi.org/10.1016/j.cad.2010.04.002}.
		
		\bibitem{Review2022} Sun, Y., Jia, J., Xu, J., Chen, M., and Niu, J., Path, Feedrate and Trajectory Planning for Free-Form Surface Machining: A State-of-the-Art Review, Chinese Journal of Aeronautics, 2022, 35(8): 12–29. \url{https://doi.org/10.1016/j.cja.2021.06.011}.
		
		\bibitem{Chiou2002} Chiou, C. J., and Lee, Y. S., A Machining Potential Field Approach to Tool Path Generation for Multi-Axis Sculptured Surface Machining, Computer-Aided Design, 2002, 34: 357–371. \url{https://doi.org/10.1016/s0010-4485(01)00102-6}.
		
		\bibitem{Feedrate_2014} Zhang, K., and Tang, K., An Efficient Greedy Strategy for Five-axis Tool Path Generation on Dense Triangular Mesh, The International Journal of Advanced Manufacturing Technology, 2014, 74(9–12): 1539–1550. \url{https://doi.org/10.1007/s00170-014-6083-1}.
		
		\bibitem{Cutting_force_2005} Lamikiz, A., Lacalle, L. N. L., Sánchez, J. A., and Salgado, M. A., Cutting Force Integration at The CAM Stage in the High-speed Milling of Complex Surfaces, International Journal of Computer Integrated Manufacturing, 2005, 18(7): 586–600. \url{https://doi.org/10.1080/09511920500069309}.
		
		\bibitem{Giri2005} Giri, V., Bezbaruah, D., Bubna, P., and Choudhury, A. R., Selection of Master Cutter Paths in Sculptured Surface Machining by Employing Curvature Principle, International Journal of Machine Tools and Manufacture, 2005, 45: 1202–1209. \url{https://doi.org/10.1016/j.ijmachtools.2004.12.008}.
		
		\bibitem{Li2011} Li, L. L., Zhang, Y. F., Li, H. Y., and Geng, L., Generating Tool-Path with Smooth Posture Change for Five-Axis Sculptured Surface Machining Based on Cutter's Accessibility Map, The International Journal of Advanced Manufacturing Technology, 2011, 53(5-8): 699–709. \url{https://doi.org/10.1007/s00170-010-2849-2}.
		
		\bibitem{Su2020} Su, C., Jiang, X., Huo, G., Sun, Y., and Zheng, Z., Initial Tool Path Selection of the Iso-Scallop Method Based on Offset Similarity Analysis for Global Preferred Feed Directions Matching, The International Journal of Advanced Manufacturing Technology, 2020, 106(7-8): 2675–2687. \url{https://doi.org/10.1007/s00170-019-04789-6}.
		
		\bibitem{Kumazawa2015} Kumazawa, G. H., Feng, H. Y., and Fard, M. J. B., Preferred Feed Direction Field: A New Tool Path Generation Method for Efficient Sculptured Surface Machining, Computer-Aided Design, 2015, 67-68: 1–12. \url{https://doi.org/10.1016/j.cad.2015.04.011}.
		
		\bibitem{LiuXu2015} Liu, X., Li, Y., Ma, S., and Lee, C. H., A Tool Path Generation Method for Freeform Surface Machining by Introducing the Tensor Property of Machining Strip Width, Computer-Aided Design, 2015, 66: 1–13. \url{https://doi.org/10.1016/j.cad.2015.03.003}.
		
		\bibitem{XuKe2019} Xu, K., and Li, Y., Region Based Five-Axis Tool Path Generation for Freeform Surface Machining via Image Representation, Robotics and Computer-Integrated Manufacturing, 2019, 57: 230–240. \url{https://doi.org/10.1016/j.rcim.2018.12.006}.
		
		\bibitem{Ma2020} Ma, J., Lu, X., Li, G., Qu, Z., and Qin, F., Toolpath Topology Design Based on Vector Field of Tool Feeding Direction in Sub-Regional Processing for Complex Curved Surface, Journal of Manufacturing Processes, 2020, 52: 44–57. \url{https://doi.org/10.1016/j.jmapro.2020.01.036}.
		
		\bibitem{SunShuoxue2017} Sun, Y., Sun, S., Xu, J., and Guo, D., A Unified Method of Generating Tool Path Based on Multiple Vector Fields for CNC Machining of Compound NURBS Surfaces, Computer-Aided Design, 2017, 91: 14–26. \url{https://doi.org/10.1016/j.cad.2017.04.003}.
		
		\bibitem{ZCQ2024} Zhang, C., Yuan, C., Shen, L., and Ma, H., Global Tool Path Planning Method for Smooth and Length-optimal Machining Based on Vector Fields, The International Journal of Advanced Manufacturing Technology, 2024, 134(1-2): 245–259. \url{https://doi.org/10.1007/s00170-024-14114-5}.
		
		\bibitem{Huo2019} Huo, G., Jiang, X., Su, C., Lu, Z., Sun, Y., Zheng, Z., and Xue, D., CNC Tool Path Generation for Freeform Surface Machining Based on Preferred Feed Direction Field, International Journal of Precision Engineering and Manufacturing, 2019, 20(5): 777–790. \url{https://doi.org/10.1007/s12541-019-00084-2}.
		
		\bibitem{Zou2021P} Zou, Q., Length-Optimal Tool Path Planning for Freeform Surfaces with Preferred Feed Directions Based on Poisson Formulation, Computer-Aided Design, 2021, 139: 103072. \url{https://doi.org/10.1016/j.cad.2021.103072}.
		
		\bibitem{Sun2018Iso} Sun, S., Sun, Y., Xu, J., and Lee, Y., Iso-planar Feed Vector-fields-based Streamline Tool Path Generation for Five-axis Compound Surface Machining with Torus-end Cutters, Journal of Manufacturing Science and Engineering, 2018, 140(7): 071013. \url{https://doi.org/10.1115/1.4039653}.
		
		\bibitem{Li_2025} Li, Y., Li, C., Huang, J., Yan, G., Xu, J., and Liu, K., Tool Path Planning Method for Parametric Surfaces Based on the Piecewise Coons Stream Function Reconstruction on Hierarchical T-meshes, Journal of Manufacturing Science and Engineering, 2025, 147(9): 091008. \url{https://doi.org/10.1115/1.4069010}.
		
		\bibitem{Huang_2025} Huang, J., Li, C., Li, Y., Liu, K., and Xu, J., Streamlined Toolpath Planning Based on Adaptively Hierarchical Quadrilateral Meshes for Polygonal Parametric Surfaces, Computer-Aided Design, 2025, 188: 103929. \url{https://doi.org/10.1016/j.cad.2025.103929}.
		
		\bibitem{Liang2020} Liang, F., Kang, C., and Fang, F., A Smooth Tool Path Planning Method on NURBS Surface Based on the Shortest Boundary Geodesic Map, Journal of Manufacturing Processes, 2020, 58: 646–658. \url{https://doi.org/10.1016/j.jmapro.2020.08.047}.
		
		\bibitem{Liang2022} Liang, F., Kang, C., and Fang, F., Tool Path Planning on Triangular Mesh Surfaces Based on the Shortest Boundary Path Graph, International Journal of Production Research, 2022, 60(9): 2683–2702. \url{https://doi.org/10.1080/00207543.2021.1887535}.
		
		\bibitem{Crane_2017} Crane, K., Weischedel, C., and Wardetzky, M., The Heat Method for Distance Computation, Communications of the ACM, 2017, 60(11): 90–99. \url{https://doi.org/10.1145/3131280}.
		
		\bibitem{Zou2021} Zou, Q., Robust and Efficient Tool Path Generation for Machining Low-Quality Triangular Mesh Surfaces, International Journal of Production Research, 2021, 59(24): 7457–7467. \url{https://doi.org/10.1080/00207543.2020.1842939}.
				
		\bibitem{Farouki2014} Farouki, R. T., Han, C. Y., and Li, S., Inverse Kinematics for Optimal Tool Orientation Control in 5-Axis CNC Machining, Computer Aided Geometric Design, 2014, 31(1): 13-26. \url{https://doi.org/10.1016/j.cagd.2013.11.002}.
		
		\bibitem{Bizzarri2023} Bizzarri, M., Bo, P., and Barto\v{n}, M., Screw Rotor Manufacturing via 5-Axis Flank CNC Machining Using Conical Tools, Computer Aided Geometric Design, 2023, 100: 102168. \url{https://doi.org/10.1016/j.cagd.2022.102168}.
		
		\bibitem{motion1} {Barto\v{n}}, M., Bizzarri, M., Rist, F., Sliusarenko, O., and Pottmann, H., Geometry and Tool Motion Planning for Curvature Adapted CNC Machining, ACM Transactions on Graphics, 2021, 40: 1-16. \url{https://doi.org/10.1145/3450626.3459837}.
		
		\bibitem{motion2} Chichell, J., Bizzarri, M., Echevarrieta, J., and {Barto\v{n}}, M., Evolution-based Tool Path and Motion Planning Optimization for 5-axis CNC Machining of Free-form Surfaces, Computer-Aided Design, 2025, 190: 103951. \url{https://doi.org/10.1016/j.cad.2025.103951}.
		
		\bibitem{motion3} Kruppa, K., Chichell, J., Bizzarri, M., and {Barto\v{n}}, M., On Tool Wear Optimized Motion Planning for 5-axis CNC Machining of Free-form Surfaces Using Toroidal Cutting Tools, Computer-Aided Design, 2025, 189: 103952. \url{https://doi.org/10.1016/j.cad.2025.103952}.
		
		\bibitem{CNN_2015} LeCun, Y., Bengio, Y., and Hinton, G., Deep learning, Nature, 2015, 521(7553): 436–444. \url{https://doi.org/10.1038/nature14539}.
		
		\bibitem{Marei_2021} Marei, M., Zaatari, S. E., and Li, W., Transfer Learning Enabled Convolutional Neural Networks for Estimating Health State of Cutting Tools, Robotics and Computer-Integrated Manufacturing, 2021, 71: 102145. \url{https://doi.org/10.1016/j.rcim.2021.102145}.
		
		\bibitem{OTPCNN} Kukreja, A., Pande, S., Optimal Toolpath Planning Strategy Prediction Using Machine Learning Technique, Engineering Applications of Artificial Intelligence, 2023, 123: 106464. \url{https://doi.org/10.1016/j.engappai.2023.106464}.
		
		\bibitem{Feng_2024} Feng, Y., Ma, H., Shen, L., and Yuan, C., Real-Time Tool-Path Planning Using Deep Learning for Subtractive Manufacturing, IEEE Transactions on Industrial Informatics, 2024, 20(4): 5979–5988. \url{https://doi.org/10.1109/tii.2023.3342474}.
		
		\bibitem{Tang_2025} Tang, W., and Yang, Z., UNet-assisted Parameterization for B-spline Surface Approximation, Computers \& Graphics, 2025, 132(c): 104416. \url{https://doi.org/10.1016/j.cag.2025.104416}.
		
		\bibitem{Varadhan_1967} Varadhan, S. R. S., On the Behavior of the Fundamental Solution of the Heat Equation with Variable Coefficients, Communications on Pure and Applied Mathematics, 1967, 20(2): 431–455. \url{https://doi.org/10.1002/cpa.3160200210}.
		
		\bibitem{Mesh_2010} Botsch, M., Kobbelt, L., Pauly, M., Alliez, P., and Lévy, B., Polygon Mesh Processing, A K Peters/CRC Press, Boca Raton, FL, USA, 2010.
		
		\bibitem{Knot_1985} Lyche, T., Cohen, E., and Mørken, K., Knot Line Refinement Algorithms for Tensor Product B-spline Surfaces, Computer Aided Geometric Design, 1985, 2(1–3): 133–139. \url{https://doi.org/10.1016/0167-8396(85)90016-0}.
		
		\bibitem{UNet_2015} Ronneberger, O., Fischer, P., and Brox, T., U-net: Convolutional Networks for Biomedical Image Segmentation, Medical Image Computing and Computer-Assisted Intervention, Springer, 2015: 234–241. \url{https://doi.org/10.1007/978-3-319-24574-4_28}.
		
		\bibitem{Residual_2016} He, K., Zhang, X., Ren, S., and Sun, J., Deep Residual Learning for Image Recognition, IEEE Conference on Computer Vision and Pattern Recognition, 2016: 770–778. \url{https://doi.org/10.1109/CVPR.2016.90}.
		
		\bibitem{cuDNN_2014} Chetlur, S., Woolley, Cliff., Vandermersch, P., Cohen, J., Tran, J., Catanzaro, B., and Shelhamer, E., cuDNN: Efficient Primitives for Deep Learning, arXiv preprint arXiv:1410.0759, 2014. \url{https://doi.org/10.48550/arXiv.1410.0759}.
		
		\bibitem{Batch_2016} Keskar, N. S., Mudigere, D., Jorge, N., Smelyanskiy, M., and Tang, P. T. P., On Large-batch Training for Deep Learning: Generalization Gap and Sharp Minima, International Conference on Learning Representations, Toulon, France, 2017. \url{https://dblp.org/rec/conf/iclr/KeskarMNST17}.
		
		\bibitem{Adam_2015} Kingma, D. P., and Ba, J., Adam: A Method for Stochastic Optimization, International Conference on Learning Representations, San Diego, CA, USA, 2015. \url{https://dblp.org/rec/journals/corr/KingmaB14}.
		
		\bibitem{Early_1998} Prechelt, L., Early Stopping - But When?, Neural Networks: Tricks of the Trade, Springer Berlin Heidelberg, 1998: 55–69. \url{https://doi.org/10.1007/3-540-46864-5_4}.
		
		
	\end{thebibliography}

\end{document}